\documentclass[%
 reprint,
 amsmath,amssymb,
 aps, physrev,
 superscriptaddress,
]{revtex4-2}

\usepackage{graphicx}
\usepackage{ragged2e}
\usepackage{dcolumn}
\usepackage{bm}
\pdftrailerid{}
\usepackage{subcaption}
\usepackage{graphicx}
\usepackage{amsmath}
\usepackage{amssymb}
\usepackage{bm}
\usepackage{hyperref}
\usepackage{subcaption}
\usepackage{physics}
\usepackage{amsthm}
\usepackage{float}
\usepackage[dvipsnames]{xcolor}

\makeatletter
\long\def\@makecaption#1#2{\par\vskip\abovecaptionskip\begingroup\small\rmfamily\sbox\@tempboxa{\let\\\heading@cr\@make@capt@title{#1}{#2}}\@ifdim{\wd\@tempboxa >\hsize}{\begingroup\samepage\justifying\let\footnote\@footnotemark@gobble\@make@capt@title{#1}{#2}\par\endgroup}{\global\@minipagefalse\hb@xt@\hsize{\hfil\unhbox\@tempboxa\hfil}}\endgroup\vskip\belowcaptionskip}
\makeatother
\begin{document}

\title{One Quantum Circuit, Two Hamiltonians: When Discretization Creates Integrability}

\author{Pratik Patnaik}
\affiliation{Department of Physics, Colorado School of Mines, 1523 Illinois St, Golden, CO 80401, USA}
\affiliation{Quantum Engineering Program, Colorado School of Mines, 1523 Illinois St, Golden, CO 80401, USA}

\author{Logan E. Hillberry}
\affiliation{JILA, NIST and the University of Colorado, Boulder, CO 80309, USA}

\author{Toma\v{z} Prosen}
\affiliation{Faculty of Mathematics and Physics, University of Ljubljana, Jadranska 19, SI-1000 Ljubljana, Slovenia}
\affiliation{Institute of Mathematics, Physics, and Mechanics, Jadranska 19, SI-1000 Ljubljana, Slovenia}

\author{Lincoln D. Carr}
\affiliation{Department of Physics, Colorado School of Mines, 1523 Illinois St, Golden, CO 80401, USA}
\affiliation{Quantum Engineering Program, Colorado School of Mines, 1523 Illinois St, Golden, CO 80401, USA}
\affiliation{Department of Applied Mathematics and Statistics, Colorado School of Mines, 1523 Illinois St, Golden, CO 80401, USA}
\affiliation{Institute of Science and Technology Austria (ISTA), Am Campus 1, 3400 Klosterneuburg, Austria}

\date{\today}
\begin{abstract}
Quantum computers simulate the dynamics of materials by discretizing time, replacing the continuous evolution by a quantum circuit of gates applied in layers, a procedure called Trotterization. The simulation is faithful only if the circuit maintains the conservation laws of the material. Quantum cellular automata, circuits in which each layer updates every other qubit according to the state of its neighbors, share the layered form of a Trotter step and have been run on quantum processors. In the Goldilocks automata a qubit is rotated when its two neighbors differ, and for two families of gates these circuits are integrable, with an extensive set of conservation laws. We ask whether the continuous-time dynamics that these circuits discretize is integrable as well. For the first family it is. The dynamics is the cluster-state model of measurement-based quantum computing in a transverse field, tuned exactly to its quantum critical point. It is solvable as non-interacting fermions, and its conservation laws persist smoothly through Trotterization, each with a partner in the circuit at every step size. For the second family, which differs from the first only by an extra half turn of each qubit, our numerical evidence shows that the continuous-time dynamics is chaotic, so here discretization creates integrability. The reason is the half turn, which in the circuit becomes a phase gate between each pair of neighboring qubits, and these phases cancel between successive layers. Under the Jordan--Wigner map only the first family of gates gives non-interacting fermions in continuous time, and among rules on three neighboring qubits only the Goldilocks rule and its complement do. When we break integrability by mixing in a second rule, the sectors of the conserved currents fall into islands that the perturbation never connects at any strength, including on rings with an odd number of qubits, which the circuits cannot realize because they update every other qubit. Inside each island the dynamics becomes chaotic as the strength of the second rule grows.
\end{abstract}

\maketitle

\section{\label{sec:intro}Introduction}

Digital quantum simulators reproduce the dynamics of a Hamiltonian by Trotterization. Time is discretized, and each step applies the parts of the Hamiltonian as successive layers of gates, according to the Suzuki--Trotter formula, here to first order~\cite{trotter_1959,suzuki_1976}. The approximation improves as the step shrinks, and at large steps discretization is known to change the physics. The classical example is the logistic equation, a solvable law of saturating growth. Its forward-Euler discretization is the logistic map, which becomes chaotic beyond a critical step~\cite{may_1976}. Quantum Trotterization shows the same threshold. Trotter errors stay bounded while the discretized dynamics is regular, and proliferate once it turns chaotic~\cite{heyl_2019,sieberer_2019}. Beyond accuracy, conservation laws determine whether an isolated many-body system thermalizes~\cite{srednicki_chaos_1994,dalessio_quantum_2016,rigol_relaxation_2007,vidmar_generalized_2016} and, for free fermions, whether a classical computer can simulate it~\cite{valiant_2002,terhal_divincenzo_2002}. We find a discretization that changes the physics in the opposite direction. For one family of gates our numerical evidence shows that the Hamiltonian a quantum circuit discretizes is chaotic, while the circuit is integrable and has an extensive set of local conservation laws, called charges in quantum many-body dynamics. Here discretization creates integrability where the continuous dynamics has none. 

The circuits in question are quantum cellular automata (QCA). A QCA evolves a lattice of qubits in discrete time steps by the same local unitary everywhere, with information spreading at a bounded speed, and QCA were introduced as a model of quantum computation~\cite{farrelly_review_2020,arrighi_overview_2019}. In the brickwork form used here, alternate layers update alternate qubits, each conditioned on its two neighbors, and a first-order Trotter step of a local, translation-invariant Hamiltonian is a QCA of this kind. QCA also generate complex, entangled dynamics from simple local rules~\cite{hillberry_entangled_2021}, and they have been run on a superconducting processor with up to 23 qubits~\cite{jones_small-world_2022}, on a dual-species Rydberg array of up to 35 neutral atoms~\cite{white_2026}, and, for a single particle, as Dirac automata on trapped ions and photons~\cite{huerta_alderete_2020,suprano_2024}.

We address three questions: (i) When does a local circuit rule have an integrable continuous-time counterpart? (ii) How do the conservation laws of a circuit and its Hamiltonian correspond as the time step varies? (iii) When a second rule is mixed in, what happens to the conserved structure of the Hamiltonian, and to the dynamics it constrains?

We answer them for the Goldilocks QCA, whose gate acts on a qubit only when its two neighbors differ, a rule that balances activity and stasis~\cite{hillberry_entangled_2021}; their brickwork circuits are integrable and map to free fermions for two families of gates~\cite{hillberry_integrability_2024}. We call the two families the rotation family and the half-turn family. They differ by a half turn about the axis that defines the qubit states $0$ and $1$, which we call the control axis. On the rotation family, replacing each controlled gate by its generator and summing over sites yields the Hamiltonian whose Trotter steps give the circuit. This Hamiltonian is invariant under translation by one site. We prove that it maps to free fermions and identify it as the transverse-field cluster model~\cite{pachos_plenio_2004,doherty_bartlett_2009} at its critical point, which separates the cluster phase of measurement-based quantum computing from a paramagnet. As in the mapping of Lahtinen and Ardonne~\cite{lahtinen_ardonne_2015}, the fermions form two Ising chains, one on each sublattice. We obtain every conservation law of the model that is local and quadratic in the fermions, and its Trotter steps stay integrable at every step size. On the half-turn family the Hamiltonian is interacting, and chaotic in our numerics, yet the circuit is that of the rotation family conjugated by $\hat\sigma^z$ on every other qubit. At the full step the half-turn circuit is therefore also a Trotter step of a free Hamiltonian. Which Hamiltonian a circuit discretizes is set by its gates at smaller steps, and the fractional powers of the half-turn gate are the Trotter steps of the chaotic Hamiltonian. Under the Goldilocks rule the half turn becomes a controlled-$Z$ gate on each pair of neighbors. The gates of successive layers cancel, leaving the rotation reversed on every other qubit.

Reference~\cite{hillberry_integrability_2024} asks whether one can classify all the QCA that map to free fermions. For the continuous-time dynamics we answer it among three-site rules. Only the Goldilocks rule and its complement give free Hamiltonians, and only in the Goldilocks rule do the controlled-$Z$ gates cancel. Each parameter of the single-qubit gate then has a distinct role. The sign of the determinant determines whether the Hamiltonian is free. A half turn flips that sign, and in the Hamiltonian it becomes a phase that depends on the two neighbors, which is an interaction between the fermions. The azimuth of the rotation axis about the control axis can be removed by rotating each qubit about the control axis. The rotation angle is the time step.

Questions (ii) and (iii) concern the charges themselves. For the rotation family the local charges of the circuit and the Hamiltonian correspond one to one at every step size, with corrections set by the tangent of half the rotation angle. For the half-turn family they correspond only at the full step. This tangent appears in the circuit charges of Ref.~\cite{hillberry_integrability_2024} and is the coefficient of the correction that the order of the two layers adds to the conserved energies (Sec.~\ref{sec:chargemap}). When a second rule is mixed in, the sectors of certain conserved currents still split into islands that the perturbation never connects, as for the circuit~\cite{patnaik_paper1_2026}. In the Hamiltonian, through one-site translation, this holds also for currents and rings that no brickwork circuit can realize, and inside each island the dynamics is chaotic.

Trotterizing an integrable Hamiltonian can give an integrable circuit; for example, the Trotterized XXZ chain conserves an extensive set of local charges at every step~\cite{vanicat_integrable_2018,vernier_integrable_2023}, homogeneous brickwork circuits of magnetization-conserving two-qubit gates are integrable for generic gates~\cite{znidaric_2025}, and integrable Floquet protocols can be built from noncommuting integrable parts~\cite{gritsev_polkovnikov_2017}. Paletta and Prosen study the integrability of quantum and stochastic deformations of the interacting integrable automaton rule 54~\cite{paletta_prosen_2026}. Integrability is expected to carry over in this direction, since the circuit approaches the Hamiltonian evolution smoothly as the step goes to zero, although integrability at a finite step requires special structure. The Ablowitz--Ladik discretization of the nonlinear Schr\"odinger equation is the classic example. It preserves integrability, where the standard discrete nonlinear Schr\"odinger equation does not~\cite{ablowitz_ladik_1975,ablowitz_ladik_1976,kevrekidis_2009}. In the reverse direction, a special step can make the Trotter circuit of a non-integrable Hamiltonian integrable. The PXP model of Rydberg arrays shows level repulsion and is not integrable~\cite{turner_weak_2018,turner_quantum_2018}. Its Trotter circuit at step $\pi/2$ is the reversible automaton Rule 201, which is integrable, with interacting quasiparticles that move ballistically~\cite{wilkinson_exact_2020,iadecola_nonergodic_2020}. As the step varies, the scars of the PXP model connect to eigenstates of this automaton~\cite{giudici_unraveling_2023}. Near that step the circuit is chaotic apart from a few special eigenstates~\cite{iadecola_nonergodic_2020}. Rule 201 is a classical automaton, which permutes product states; as the PXP automaton it has been run on a Rydberg array~\cite{white_2026}. Unlike this special case, the Goldilocks circuits create superpositions, entanglement and complexity and map to free fermions for a whole family of gates~\cite{hillberry_entangled_2021,hillberry_integrability_2024}. The 23-qubit experiment on a superconducting processor used a gate from this family, the Hadamard, on an open chain~\cite{jones_small-world_2022}. On a ring the same circuit is integrable, while the Hamiltonian generated by its gate is chaotic. Here a whole family of gates gives a free circuit at the full step, while its fractional steps discretize an interacting Hamiltonian.

The third question concerns integrability that is broken weakly. Conserved charges then deform into quasiconserved operators~\cite{mierzejewski_approximate_2015,kurlov_quasiconserved_2022}, whose support grows quadratically with the strength of the perturbation~\cite{mierzejewski_approximate_2015}, and the dynamics prethermalizes before it thermalizes~\cite{bertini_prethermalization_2015}. In weakly perturbed classical spin chains, chaos typically sets in long before the conserved quantities drift~\cite{kim_confined_2025}. Stability results of Kolmogorov--Arnold--Moser type hold for finite quantum systems~\cite{brandino_glimmers_2015,burgarth_kolmogorov-arnold-moser_2021}. When a second rule is mixed into the Goldilocks circuits, the sectors of a current of range $d$ on a ring of $N$ qubits fall into islands, which the perturbation never connects, when $N/\gcd(d,N)$ is a power of an odd prime~\cite{patnaik_paper1_2026}. Because the island projectors are combinations of translations, the islands differ from Hilbert-space fragmentation~\cite{moudgalya_hilbert_2022,kovacs_operator_2026}. Here we ask what becomes of this structure in the Hamiltonian, whose symmetry under translation by a single site the brickwork circuit lacks. The Hamiltonian reaches rings of odd length and currents of odd range there, which no brickwork circuit realizes.

Section~\ref{sec:model} builds the Hamiltonian, proves that it maps to free fermions and gives the conditions on the gate and the rule, answering (i). Section~\ref{sec:clocks} compares the charges of the circuit and the Hamiltonian, answering (ii). Section~\ref{sec:islands} mixes in a second rule and derives the islands of the Hamiltonian, and Sec.~\ref{sec:dynamics} studies the dynamics inside an island; together they answer (iii). Section~\ref{sec:conclusion} answers the three questions and discusses experiments on digital and analog hardware.

\section{\label{sec:model}Continuous-time Hamiltonian}

We derive the Hamiltonian whose Trotter steps give a Goldilocks circuit and find when it maps to free fermions. The free gates of the circuit form two families (Sec.~\ref{sec:rule}). For the first, the Hamiltonian is the transverse-field cluster model at its critical point. We find all of its local conservation laws that are quadratic in the fermions. For the second, which adds a half turn about the $z$ axis, the Hamiltonian is interacting (Sec.~\ref{sec:branches}).

\subsection{\label{sec:rule}From circuit to Hamiltonian}

A Goldilocks circuit acts on a ring of $N$ qubits, labeled $j=0,\dots,N-1$. The circuit updates qubit $j$ with a doubly controlled gate, which generalizes the Toffoli gate by applying a single-qubit unitary $\hat V$ in place of a NOT. The gate acts when the two neighbors of qubit $j$ are in an activating configuration,
\begin{align}
  \hat u_j&=\hat C^{(R)}_j \hat V_j+\big(\hat{\mathbb I}-\hat C^{(R)}_j\big),
  \label{eq:update-gate}\\
  \hat C^{(R)}_j&=\!\!\sum_{x:\,b_x=1}\!\!\hat P^{x}_{j-1,j+1}.
  \label{eq:control}
\end{align}
Here $\hat P^{x}_{j-1,j+1}$ projects the two neighbors onto configuration $x=2x_{j-1}+x_{j+1}$, where $x_j=0$ or $1$ is the state of qubit $j$. A rule is a choice of activating configurations, labeled $T_R$ with $R=\sum_x b_x2^x$, where $b_x=1$ if configuration $x$ activates the gate. The letter $T$ marks a rule on three sites, as in Ref.~\cite{hillberry_entangled_2021}, where $F$ marks a rule on five sites.

The Goldilocks rule $T_6$ activates on $x=1$ and $2$, when the two neighbors differ,
\begin{align}
  \hat C^{(6)}_j=\hat P^1_{j-1}\hat P^0_{j+1}+\hat P^0_{j-1}\hat P^1_{j+1}
   =\tfrac12\big(\hat{\mathbb I}-\hat\sigma^z_{j-1}\hat\sigma^z_{j+1}\big),
  \label{eq:C6}
\end{align}
with $\hat P^0_j=\lvert0\rangle\langle0\rvert_j$ and $\hat P^1_j=\lvert1\rangle\langle1\rvert_j$. Its complement $T_9$ activates when the two neighbors agree. The rule $T_1$, which we add as a perturbation in Sec.~\ref{sec:islands}, requires both neighbors in $\lvert0\rangle$. The rule $T_7$ activates in the configurations of $T_1$ and of $T_6$ together. The control reads the neighbors only through their $\hat\sigma^z$ eigenvalues, so we call the $z$ axis the control axis.

We call the gates on even sites the even layer and the gates on odd sites the odd layer. Two gates of one layer act on different qubits and read only qubits of the other layer, so they commute. One step of the circuit applies the even layer and then the odd layer,
\begin{align}
  \hat U&=\hat U^{\rm odd}\hat U^{\rm even},\nonumber\\
  \hat U^{\rm even}&=\prod_{j\ {\rm even}}\hat u_j,\qquad
  \hat U^{\rm odd}=\prod_{j\ {\rm odd}}\hat u_j .
  \label{eq:brickwork}
\end{align}
This brickwork requires $N$ even. On a ring with $N$ odd, sites $0$ and $N-1$ are both even and are neighbors, so their gates do not commute. The even layer then depends on the order in which its gates act. The Hamiltonian below is defined for every $N$, and we use it on rings with $N$ odd in Sec.~\ref{sec:islands}.

We write the single-qubit gate as in Ref.~\cite{patnaik_paper1_2026},
\begin{align}
  \hat V(\varphi,\upsilon,\beta,\gamma)&=e^{i\varphi}\begin{pmatrix}\cos\frac\upsilon2&-e^{i\gamma}\sin\frac\upsilon2\\ e^{i\beta}\sin\frac\upsilon2&e^{i(\beta+\gamma)}\cos\frac\upsilon2\end{pmatrix}
  \nonumber\\
  &=e^{i[\varphi+(\beta+\gamma)/2]}\,\hat R_z(\beta)\,\hat R_y(\upsilon)\,\hat R_z(\gamma),
  \label{eq:Vparam}
\end{align}
with $\hat R_y(\upsilon)=e^{-i\upsilon\hat\sigma^y/2}$ and $\hat R_z(\beta)=e^{-i\beta\hat\sigma^z/2}$ the rotations about the $y$ and $z$ axes. Goldilocks circuits map to free fermions when $\varphi=0$ and $\beta+\gamma=w\pi$ with integer $w$~\cite{hillberry_integrability_2024}.

The free gates form two families, one for even $w$ and one for odd $w$,
\begin{align}
  \hat V_{\rm rot}(\upsilon,\beta)&=\hat V(0,\upsilon,\beta,-\beta)
   =e^{-i(\upsilon/2)(-\sin\beta\,\hat\sigma^x+\cos\beta\,\hat\sigma^y)},
  \label{eq:Vrot}\\
  \hat V_{\rm ht}(\upsilon,\beta)&=\hat V(0,\upsilon,\beta,\pi-\beta)
   =\hat V_{\rm rot}(\upsilon,\beta)\,\hat\sigma^z .
  \label{eq:Vht}
\end{align}
A gate of the rotation family, Eq.~\eqref{eq:Vrot}, is the rotation $\hat R_{\mathbf u}(\upsilon)=e^{-i(\upsilon/2)\,\mathbf u\cdot\hat{\boldsymbol\sigma}}$ by the angle $\upsilon$ about the axis $\mathbf u=(-\sin\beta,\cos\beta,0)$ in the $xy$ plane, perpendicular to the control axis. A gate of the half-turn family, Eq.~\eqref{eq:Vht}, applies a half turn about the control axis and then the same rotation. Reference~\cite{hillberry_integrability_2024} writes these gates as $\hat V_{\rm free}(\alpha,\beta,\pm)$, with $\upsilon=2\alpha$, the sign $+$ for the rotation family and $-$ for the half-turn family.

We replace each gate by its generator, taken with the principal logarithm, and sum over sites, which gives the Hamiltonian
\begin{align}
  \hat H_{\rm QCA}=J\sum_j\hat C^{(R)}_j\,(i\log \hat V)_j .
  \label{eq:Hqca}
\end{align}
Two terms of one layer commute, for the same reason as their gates. A first-order Trotter step of $\hat H_{\rm QCA}$ evolves with the terms on even sites for a time $\Delta t$ and then with the terms on odd sites for the same time. Each half of the step is a layer of gates $\hat V^{J\Delta t}$ under the control $\hat C^{(R)}$. At $J=\Delta t=1$ the Trotter step is the Goldilocks circuit of Eq.~\eqref{eq:brickwork}. The Hamiltonian is invariant under translation by one site, while the circuit is invariant only under translation by two.

\subsection{\label{sec:free-ham}Free-fermion solution and conservation laws}

We start from one gate, the quarter turn
\begin{align}
  \hat V_0=\hat V_{\rm rot}(\tfrac\pi2,0)=e^{-i\frac\pi4\hat\sigma^y},\qquad
  i\log \hat V_0=\frac\pi4\hat\sigma^y,
  \label{eq:gateV}
\end{align}
a rotation about $y$, perpendicular to the control axis. Every other gate of the rotation family differs from it only in rotation angle and by a rotation about the control axis (Sec.~\ref{sec:branches}). With Eqs.~\eqref{eq:C6} and \eqref{eq:gateV}, the local term is
\begin{align}
  \hat h_j=J\,\hat C^{(6)}_j\,(i\log \hat V_0)_j
   =g\big(\hat\sigma^y_j-\hat\sigma^z_{j-1}\hat\sigma^y_j\hat\sigma^z_{j+1}\big),
  \label{eq:density}
\end{align}
a field along $y$ on qubit $j$ that acts only when its two neighbors differ, with $g=J\pi/8$. We call $g\hat\sigma^y_j$ the field term and $-g\hat\sigma^z_{j-1}\hat\sigma^y_j\hat\sigma^z_{j+1}$ the cluster term. A gate of the rotation family with angle $\upsilon$ gives the same local term with $g=J\upsilon/4$.
Rotating the spin axes so that $y$ becomes $x$ turns $\hat H_{T_6}=\sum_j\hat h_j$ into $-g\sum_j(\hat\sigma^z_{j-1}\hat\sigma^x_j\hat\sigma^z_{j+1}-\hat\sigma^x_j)$. This is the transverse-field cluster model~\cite{pachos_plenio_2004,doherty_bartlett_2009}, whose ground state without the field is the cluster state of measurement-based quantum computation. Up to a rotation about $z$ and the energy scale, the same Hamiltonian is the domain-wall hopping term of the scar model of Iadecola and Schecter~\cite{iadecola_quantum_2020}. Here the cluster coupling equals the field, which places the model at its transition between the cluster phase and a paramagnet~\cite{doherty_bartlett_2009}, where its single-particle band, derived below, is gapless. The control $\tfrac12(\hat{\mathbb I}-\hat\sigma^z_{j-1}\hat\sigma^z_{j+1})$ weights the field and the cluster term equally, so every gate that gives a free-fermion Hamiltonian gives this critical point (Sec.~\ref{sec:crit-gate}), with the rotation angle setting only the overall energy scale.

The parity $\hat{\mathcal P}=\prod_j\hat\sigma^y_j$ commutes with $\hat H_{T_6}$, because the cluster term anticommutes with $\hat\sigma^y$ on its two outer sites. A Jordan--Wigner transformation with its string along the rotation axis $y$ of the gate maps $\hat H_{T_6}$ to free fermions in each sector of $\hat{\mathcal P}$ (Appendix~\ref{app:fermionization}). It defines a fermion annihilation operator $\hat a_j$ on each site, and with the Majorana operators $\gamma_j=\hat a_j+\hat a^\dagger_j$ and $\eta_j=i(\hat a^\dagger_j-\hat a_j)$ every Pauli string that starts and ends with $\hat\sigma^x$ or $\hat\sigma^z$ and has only $\hat\sigma^y$ in between becomes one product of two Majorana operators, one at each end, and a lone $\hat\sigma^y$ becomes the product of the two Majorana operators on its own site. Summing Eq.~\eqref{eq:density} over sites gives
\begin{align}
  \hat H_{T_6}=g\sum_j\big(-i\,\gamma_j\eta_j+i\,\eta_{j-1}\gamma_{j+1}\big).
  \label{eq:Hmaj-main}
\end{align}
The field couples the two Majorana operators of site $j$, and the cluster term couples a Majorana operator on site $j-1$ to one on site $j+1$. No term connects neighboring sites. On a ring with $N$ even, in each sector of fermion parity, the Hamiltonian therefore splits into two chains, one on the even sites and one on the odd sites. The field terms of a chain sit on its own sites, and its bonds come from the cluster terms centered on the other sublattice. With equal field and bond couplings, each chain is a transverse-field Ising chain at its critical point, written in Majorana operators. The one-site translation commutes with $\hat H_{T_6}$ and shifts every Majorana operator by one site, so it exchanges the two chains, which therefore have the same spectrum. For $N$ odd, sites $0$ and $N-1$ are both even and are neighbors, so a chain that steps by two sites passes through every site before it closes, and the two chains join into a single chain. Lahtinen and Ardonne map cluster models in a field to transverse-field Ising chains, one on each sublattice and coupled only through boundary terms set by the fermion parity, and these chains become critical together~\cite{lahtinen_ardonne_2015}.

In the operators $\hat a_j$, $\hat H_{T_6}$ is a chemical potential with a hop and a pair term between next-nearest neighbors (Appendix~\ref{app:fermionization}). In momentum space, with $k=2\pi(\nu+\tfrac12)/N$ for $\hat{\mathcal P}=+1$ and $k=2\pi\nu/N$ for $\hat{\mathcal P}=-1$ and integer $\nu$, $\hat H_{T_6}$ has a single band,
\begin{align}
  E_k=4g\,\lvert\cos k\rvert ,
  \label{eq:Ek}
\end{align}
which vanishes at $k=\pm\pi/2$. For $N$ even every energy is shared by the modes $k$ and $k+\pi$, since $E_{k+\pi}=E_k$; this degeneracy is the two identical chains seen in momentum space.

\label{sec:charges}The first conservation laws are the fermion currents. The current of range $d$ moves a fermion $d$ sites to the right minus $d$ sites to the left, and in spin operators it is the string operator
\begin{align}
  \hat\jmath_d=\sum_j\Big[\hat\sigma^x_j\,\hat\sigma^y_{j+1}\!\cdots\hat\sigma^y_{j+d-1}\,\hat\sigma^z_{j+d}
   -\big(\hat\sigma^x\!\leftrightarrow\!\hat\sigma^z\big)\Big],
  \label{eq:jspin}
\end{align}
which in fermion operators is (Appendix~\ref{app:currents})
\begin{align}
  \hat\jmath_d&=-2i\sum_j\big(\hat a^\dagger_{j+d}\hat a_j-\hat a^\dagger_j\hat a_{j+d}\big)
  \nonumber\\
   &=-4\sum_k\sin(kd)\,\hat n_k ,
  \label{eq:current}
\end{align}
with $\hat n_k=\hat a^\dagger_k\hat a_k$ the occupation of mode $k$. The currents change sign under spatial reflection and commute with $\hat H_{T_6}$ for every $d\ge1$. Two further charges are even under reflection, $\hat Q_1$, which gives the domain-wall number $(N-\hat Q_1)/2$, and $\hat Q_5$,
\begin{align}
  \hat Q_1&=\sum_j\hat\sigma^z_j\hat\sigma^z_{j+1},
  \label{eq:Q1}\\
  \hat Q_5&=\sum_j\hat\sigma^x_j\hat\sigma^x_{j+1}
   +\sum_j\hat\sigma^z_j\hat\sigma^y_{j+1}\hat\sigma^y_{j+2}\hat\sigma^z_{j+3}.
  \label{eq:Q5}
\end{align}

For $N$ even each charge has two sublattice halves. Write a charge as a sum $\hat Q=\sum_j\hat q_j$ of a density $\hat q_j$ whose leftmost site is $j$. Its halves are
\begin{align}
  [\hat Q]_{\rm e}=\sum_{j\ {\rm even}}\hat q_j,\qquad
  [\hat Q]_{\rm o}=\sum_{j\ {\rm odd}}\hat q_j,
  \label{eq:halves}
\end{align}
which are invariant under translation by two sites, and for a single Pauli string $\hat S$, $[\hat S]_s$ is the sum of $\hat S$ over the positions of its left end on sublattice $s$, and $[\hat S]$ is its sum over all positions.

$\hat H_{T_6}$ is quadratic in the Majorana operators. We call the matrix of coefficients of a quadratic operator in the single-particle modes at each momentum its Bloch matrix. For $N$ even it couples the modes $k$ and $k+\pi$, and in the basis of the two chains it has a block within each chain and two blocks that couple the chains. A local operator quadratic in the Majorana operators is conserved if and only if, at every momentum, each block is a combination of the identity and the Bloch matrix $M_E$ of a single chain,
\begin{align}
  M_O=\begin{pmatrix}
   a_{\rm e}\tilde{\mathbb I}+b_{\rm e}M_E & c\,\tilde{\mathbb I}+d\,M_E\\
   c'\tilde{\mathbb I}+d'M_E & a_{\rm o}\tilde{\mathbb I}+b_{\rm o}M_E
  \end{pmatrix},
  \label{eq:criterion}
\end{align}
with rows and columns for the even and the odd chain and coefficients that depend on momentum. The conserved operators include the currents $\hat\jmath_d$ for every range $d\ge1$ and their sublattice halves, and $\hat Q_1$, $\hat Q_5$ and the halves of $\hat Q_5$. They also include the chain Hamiltonians $\hat E_s=[\hat\sigma^y]_s-[\hat\sigma^z\hat\sigma^y\hat\sigma^z]_s$, with $\hat H_{T_6}=g(\hat E_{\rm e}+\hat E_{\rm o})$, and the chain charges $\hat F_s=[\hat\sigma^x\hat\sigma^y\hat\sigma^x]_s+[\hat\sigma^z\hat\sigma^y\hat\sigma^y\hat\sigma^y\hat\sigma^z]_s$ on each sublattice $s$. Each of the four entries of Eq.~\eqref{eq:criterion} contains charges on any number of sites (Appendix~\ref{app:conservation}). For $N$ odd the same holds with the single chain in place of two, and the conserved operators are the currents, $\hat Q_1$, $\hat Q_5$, and the full sums $\hat E_{\rm e}+\hat E_{\rm o}$ and $\hat F_{\rm e}+\hat F_{\rm o}$.

Two quadratic operators commute exactly when their Bloch matrices commute. The Bloch matrix of $\hat H_{T_6}$ is two identical $2\times2$ blocks $M_E$ with eigenvalues $\pm E_k$, nondegenerate except at the zero-mode momenta, so the matrices that commute with it are the combinations stated. For a local operator the Bloch matrix is continuous in $k$, so these isolated points do not add any conserved operators. Appendix~\ref{app:conservation} computes the Bloch matrices of the listed operators.

For operators invariant under one-site translation the criterion of Eq.~\eqref{eq:criterion} takes a simple form. The pair terms of the Hamiltonian create two fermions with opposite momenta, so each mode $k$ is coupled only to the mode $-k$. Grouping the fermion at $k$ and the hole at $-k$ into the two-component operator $(\hat a_k,\hat a^\dagger_{-k})$, the Nambu basis, makes the Bloch matrix of the Hamiltonian at each $k$ a $2\times2$ matrix, with Pauli matrices $\tilde{\boldsymbol\sigma}$ acting on the two components (Appendix~\ref{app:fermionization}). The Bloch matrices of $\hat H_{T_6}$, $\hat Q_1$ and $\hat Q_5$ are all multiples of $\mathbf e_k\cdot\tilde{\boldsymbol\sigma}$, with the unit vector $\mathbf e_k=(0,-\sin k,\cos k)$,
\begin{align}
  M_H(k)=-4g\cos k\;\mathbf e_k\!\cdot\!\tilde{\boldsymbol\sigma},
  \quad
  M_1(k)=2\,\mathbf e_k\!\cdot\!\tilde{\boldsymbol\sigma},
  \nonumber\\
  M_5(k)=4\cos2k\;\mathbf e_k\!\cdot\!\tilde{\boldsymbol\sigma},
  \label{eq:kernels}
\end{align}
so they commute at every $k$, and the Bloch matrix of each current is $\sin(kd)$ times the identity.

For $N$ even the conserved operators fall into four classes (Table~\ref{tab:charges}). A Bloch matrix proportional to the identity within one chain weights that chain's mode occupations by a function of momentum, and only the odd part of that function contributes, because $\hat n_k$ and $\hat n_{-k}$ enter the Nambu spinor with opposite signs. These are the sublattice halves of the even-range currents, each acting on one chain. A Bloch matrix proportional to $M_E$ within one chain weights its mode energies by an even function of momentum. A constant weight gives the chain Hamiltonian $\hat E_s$, and the weight $1-2\cos 2k$ gives $\hat F_s$. In general the chain charges
\begin{align}
  \hat E^{(n)}_s=i\sum_{j\in s}\big(\gamma_j\eta_{j+2n}-\eta_j\gamma_{j+2n+2}\big),
  \qquad n=0,1,2,\dots,
  \label{eq:Esn}
\end{align}
act on $2n+3$ sites and have the weight $-\cos[(2n+1)k]/\cos k$, with $\hat E^{(0)}_s=-\hat E_s$ and $\hat E^{(1)}_s=\hat F_s$. The remaining charges couple the two chains and exist only because the chains are identical. These charges do not all commute with one another, so the conserved quadratic operators form a non-abelian algebra, as in other free chains with additional local conservation laws~\cite{fagotti_conservation_2014}. Those with a Bloch matrix proportional to the identity are the odd-range currents and their halves. Those with one proportional to $M_E$ are $\hat Q_1$ and the two halves of $\hat Q_5$. Among them is the domain-wall number $\hat Q_1$, which every Goldilocks circuit conserves~\cite{hillberry_integrability_2024}. A search over every Pauli string on up to five neighboring sites, summed over either sublattice, finds no other conserved operator at $N=10$ and $12$. On these rings the commutator of a five-site string with a three-site term of the Hamiltonian spans at most seven sites, so it does not wrap around (Appendix~\ref{app:methods}). No other quadratic operators are conserved at any even $N$. Each class contains charges on any number of sites. Counting the solutions of Eq.~\eqref{eq:criterion} on a ring of $48$ sites gives $4r-5$ independent charges on at most $r\ge2$ neighboring sites (Appendix~\ref{app:methods}). Because the two chains are identical, every single-particle level is doubly degenerate, and the Hamiltonian has about twice as many local conservation laws as a free-fermion chain without degenerate levels, whose count grows as $2r$~\cite{essler_quench_2016}. Table~\ref{tab:charges} lists the members on at most five sites.

\begin{table}[t]
\caption{\label{tab:charges}The critical cluster model conserves four classes of local operators, about twice as many as a free-fermion chain without degenerate levels. Members on at most five neighboring sites, $N$ even, sorted by the entries of the Bloch matrix in Eq.~\eqref{eq:criterion}, proportional to the identity or to $M_E$, within one chain or between the two. $[\,\cdot\,]_{\rm e}$ and $[\,\cdot\,]_{\rm o}$ are the sublattice halves of Eq.~\eqref{eq:halves}.}
\begin{ruledtabular}
\begin{tabular}{ll}
Bloch matrix & Conserved operators\\
\hline
within a chain, $\propto\hat{\mathbb I}$ & $[\hat\jmath_2]_{\rm e}$, $[\hat\jmath_2]_{\rm o}$, $[\hat\jmath_4]_{\rm e}$, $[\hat\jmath_4]_{\rm o}$\\
within a chain, $\propto M_E$ & $\hat E_{\rm e}$, $\hat E_{\rm o}$, $\hat F_{\rm e}$, $\hat F_{\rm o}$\\
between chains, $\propto\hat{\mathbb I}$ & $[\hat\jmath_1]_{\rm e}$, $[\hat\jmath_1]_{\rm o}$, $[\hat\jmath_3]_{\rm e}$, $[\hat\jmath_3]_{\rm o}$\\
between chains, $\propto M_E$ & $\hat Q_1$, $[\hat Q_5]_{\rm e}$, $[\hat Q_5]_{\rm o}$\\
\end{tabular}
\end{ruledtabular}
\end{table}

\subsection{\label{sec:crit-gate}\label{sec:gate-integrability}Gates and rules with a free Hamiltonian}

Among three-site rules, a free-fermion Hamiltonian requires a gate of the rotation family, Eq.~\eqref{eq:Vrot}, and either the Goldilocks rule $T_6$ or its complement $T_9$. Write the generator of the gate as $i\log \hat V=\theta_0\hat{\mathbb I}+\boldsymbol\theta\cdot\hat{\boldsymbol\sigma}$, with rotation axis $\mathbf u=\boldsymbol\theta/\lvert\boldsymbol\theta\rvert$.

\paragraph{Gate criterion.}\label{prop:gate}
Take the Jordan--Wigner string along the same axis on every site. The local term $\hat C^{(6)}_j\,(i\log \hat V)_j$ of Eq.~\eqref{eq:Hqca} is quadratic in the Majorana operators if and only if $\theta_0=0$, $\mathbf u\perp z$ and the string runs along $\mathbf u$. Free-fermion solutions with a string that varies from site to site, or through the more general mappings of Refs.~\cite{fendley_2019,chapman_flammia_2020}, are not covered by this criterion. The level statistics of the half-turn Hamiltonian, Eq.~\eqref{eq:Hht}, at three rotation angles in Sec.~\ref{sec:branches} test for such solutions.

The proof takes three steps. First, with the Jordan--Wigner string along a fixed axis on every site, each Pauli string maps to a single product of Majorana operators, and different Pauli strings map to different products. A sum of Pauli strings is therefore quadratic exactly when each Pauli string in it is. Second, on site $j$ the Pauli matrix along the string axis is the pair $-i\gamma_j\eta_j$, while a Pauli matrix perpendicular to that axis is one Majorana operator on site $j$ times the string over every site to its left. The control $\tfrac12(\hat{\mathbb I}-\hat\sigma^z_{j-1}\hat\sigma^z_{j+1})$ contains the identity, so the local term contains $\boldsymbol\theta\cdot\hat{\boldsymbol\sigma}_j$ with no factor on the neighbors. This one-site operator is quadratic only if $\boldsymbol\theta$ points along the string, which fixes the string along the rotation axis. Third, the factor $\hat\sigma^z_{j-1}\hat\sigma^z_{j+1}$ of the control decides the rest.

If $\mathbf u\perp z$, $\hat\sigma^z$ is perpendicular to the string. The strings of $\hat\sigma^z_{j-1}$ and $\hat\sigma^z_{j+1}$ cancel outside the interval between them, and the on-site pair at $j$ removes the operators on site $j$, leaving one Majorana operator on $j-1$ and one on $j+1$, as in Eq.~\eqref{eq:Hmaj-main}. If $\mathbf u$ has a component along $z$, the three-site term contains $(\mathbf z\cdot\mathbf u)^2(\mathbf u\cdot\hat{\boldsymbol\sigma})_{j-1}(\mathbf u\cdot\hat{\boldsymbol\sigma})_j(\mathbf u\cdot\hat{\boldsymbol\sigma})_{j+1}$, a product of six Majorana operators. A nonzero $\theta_0$ leaves $\hat\sigma^z_{j-1}\hat\sigma^z_{j+1}$, which is quartic. Every gate of the half-turn family has $\theta_0\neq0$, for any branch of the logarithm (Sec.~\ref{sec:branches}), so no Jordan--Wigner map with a uniform string makes its Hamiltonian quadratic.

\paragraph{Rule criterion.}\label{sec:crit-rule}\label{prop:rule}
Take the on-site factor to satisfy the gate criterion, and let the control be any sum of products of $\hat\sigma^z$ on sites other than $j$. The local term is quadratic in the Majorana operators if and only if the control is a combination of the identity and $\hat\sigma^z_{j-1}\hat\sigma^z_{j+1}$. Among the sixteen three-site rules this leaves $T_0$, $T_6$, $T_9$ and $T_{15}$; controls that read more than the two neighbors do not add any.

With the string along $\hat y$, a product $\hat\sigma^z_{j_1}\hat\sigma^z_{j_2}$ with $j_1<j_2$ is $\eta_{j_1}\gamma_{j_2}$ times the on-site pair of every site strictly between $j_1$ and $j_2$. Multiplying by $\hat\sigma^y_j$ removes the pair at $j$, so the term is quadratic only for $j_1=j-1$ and $j_2=j+1$. An odd number of $\hat\sigma^z$ factors leaves an odd number of Majorana operators, and four or more leave at least four Majorana operators. Each product of $\hat\sigma^z$ in the control gives a different Pauli string, so each must pass this test on its own. For a three-site rule, the coefficients of $\hat\sigma^z_{j-1}$ and $\hat\sigma^z_{j+1}$ in $\hat C^{(R)}_j$ are $(b_0+b_1-b_2-b_3)/4$ and $(b_0-b_1+b_2-b_3)/4$. Both vanish only when $b_0=b_3$ and $b_1=b_2$. The rule can then depend only on whether the two neighbors agree. $T_0$ never applies the gate and $T_{15}$ always does, so the rules that apply the gate in some configurations and not in others are $T_6$ and its complement $T_9$.

Under a Jordan--Wigner map with a uniform string, the Goldilocks Hamiltonian is therefore quadratic exactly for gates of the rotation family with the rule $T_6$ or $T_9$.

\subsection{\label{sec:branches}Two families of gates}

\label{lem:branch}The free-fermion gates of the circuit form two families, and only one of them gives a free Hamiltonian. Under the free-fermion conditions $\varphi=0$, $\beta+\gamma=w\pi$ one has $\det \hat V=(-1)^{w}$. For
$w$ even, $i\log \hat V$ is traceless with axis
$(-\sin\beta,\cos\beta,0)$, which lies in the $xy$ plane. For $w$ odd,
$\hat V=\mathbf n\cdot\hat{\boldsymbol\sigma}$ with
$\mathbf n=(\sin\tfrac\upsilon2\cos\beta,\sin\tfrac\upsilon2\sin\beta,\cos\tfrac\upsilon2)$,
so $\hat V^2=\hat{\mathbb I}$ and, with the principal logarithm, $\log(-1)=i\pi$,
$i\log \hat V=-\tfrac\pi2\big(\hat{\mathbb I}-\mathbf n\cdot\hat{\boldsymbol\sigma}\big)$. The Goldilocks Hamiltonians of the two families are therefore
\begin{align}
  \hat H_{\rm rot}(\upsilon,\beta)&=\frac{J\upsilon}{4}\sum_j\big(\hat{\mathbb I}-\hat\sigma^z_{j-1}\hat\sigma^z_{j+1}\big)\,\mathbf u\cdot\hat{\boldsymbol\sigma}_j,
  \label{eq:Hrot}\\
  \hat H_{\rm ht}(\upsilon,\beta)&=-\frac{J\pi}{4}\sum_j\big(\hat{\mathbb I}-\hat\sigma^z_{j-1}\hat\sigma^z_{j+1}\big)\big(\hat{\mathbb I}-\mathbf n\cdot\hat{\boldsymbol\sigma}_j\big),
  \label{eq:Hht}
\end{align}
with $\mathbf u=(-\sin\beta,\cos\beta,0)$.
\begin{figure}[t]
  \centering
  \includegraphics[width=\linewidth]{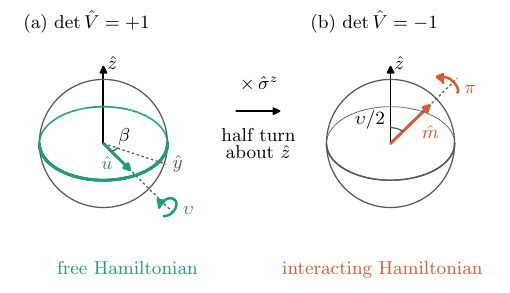}
  \caption{\label{fig:bloch}Two gates, one circuit. The integrable Goldilocks gates on the Bloch sphere, with the control axis $z$ vertical. (a)~$\det \hat V=+1$: a rotation by $\upsilon$ about an axis $\hat u$ perpendicular to $\hat z$. This family keeps integrability in continuous time. The Hamiltonian is free, and its Trotter steps are integrable at every step size, with $\upsilon=\pi\Delta t/2$ set by the Trotter step (Sec.~\ref{sec:clocks}). The azimuth $\beta$ can be removed by rotating each qubit about $z$. (b)~$\det \hat V=-1$: $\hat V=\hat R_{\mathbf u}(\upsilon)\,\hat\sigma^z$, a half turn about an axis $\mathbf n$ tilted by $\upsilon/2$ from $z$. This family breaks integrability in continuous time. The Hamiltonian is interacting, and chaotic for generic $\upsilon$. Its Trotter steps give an integrable circuit only at the full step, where the circuit equals that of (a) conjugated by $\hat Z_{\rm e}$. Under the Goldilocks rule the factor $\hat\sigma^z$, a half turn about the control axis, becomes a controlled-$Z$ gate on every bond, and these gates reverse the rotations of the even layer (Sec.~\ref{sec:branches}).}
\end{figure}

Figure~\ref{fig:bloch} shows the two families. On the rotation family, $w$ even, the gate rotates by $\upsilon$ about an axis perpendicular to the control axis, and by the gate criterion the Hamiltonian is free. On the half-turn family, $w$ odd, the gate is the same rotation composed with $\hat\sigma^z$, a half turn about the control axis: $\hat V=\hat R_{\mathbf u}(\upsilon)\,\hat\sigma^z$. The extra factor flips the determinant, and $\det \hat V=e^{-2i\theta_0}$ ties the determinant to the identity part of the generator. On the rotation family $\theta_0=0$, and on the half-turn family $\theta_0=-\pi/2$ for the principal logarithm and $\theta_0\equiv\pi/2$ modulo $\pi$ for any branch of it. Under the control the identity part becomes $(\theta_0/2)(\hat{\mathbb I}-\hat\sigma^z_{j-1}\hat\sigma^z_{j+1})$, a phase conditioned on the two neighbors, which is quartic in the Majorana operators. Since $\det \hat V=\pm1$ under the free-fermion conditions, no continuous family of free gates joins the two families.

The extra factor changes Goldilocks circuits only by a change of basis on the even sites. Under the control, $\hat\sigma^z$ on qubit $j$ becomes a controlled-$Z$ gate between $j$ and each of its neighbors, so a full layer of it is a controlled-$Z$ on every bond, the entangler of the cluster state, the same for both layers. Conjugation by this entangler reverses a layer of controlled rotations. It maps $\hat\sigma^x_j$ and $\hat\sigma^y_j$ to $\hat\sigma^z_{j-1}\hat\sigma^x_j\hat\sigma^z_{j+1}$ and $\hat\sigma^z_{j-1}\hat\sigma^y_j\hat\sigma^z_{j+1}$, which the control turns into $-\hat\sigma^x_j$ and $-\hat\sigma^y_j$. The half-turn circuit is therefore the rotation circuit with the rotation reversed on the even sites, which is the rotation circuit conjugated by $\hat Z_{\rm e}=\prod_{j\ {\rm even}}\hat\sigma^z_j$ at every rotation angle and azimuth. At the full step it is thus also the Trotter step of $\hat Z_{\rm e}\hat H_{\rm rot}\hat Z_{\rm e}$, which is $\hat H_{\rm rot}$ with the sign of its terms on even sites reversed, and is free. The two families differ at smaller steps, where the fractional powers of their gates are Trotter steps of different Hamiltonians. A single gate of the half-turn family does not map quadratic operators to quadratic ones. A full layer does, because its controlled-$Z$ factors then cover every bond and form the cluster entangler.

The half-turn Hamiltonian is interacting. As an example we take the midpoint $\upsilon=\pi/2$ of its range, where the gate is the Hadamard gate $\hat V_{\rm Had}=\hat V_{\rm ht}(\tfrac\pi2,0)$. Its generator,
\begin{align}
  i\log\hat V_{\rm Had}=-\frac\pi2\hat{\mathbb I}+\frac{\pi}{2\sqrt2}\big(\hat\sigma^x+\hat\sigma^z\big),
  \label{eq:logH}
\end{align}
has an identity part and no $\hat\sigma^y$ component, so its Hamiltonian carries the strings $\hat\sigma^z_{j-1}\hat\sigma^x_j\hat\sigma^z_{j+1}$ and $\hat\sigma^z_{j-1}\hat\sigma^z_j\hat\sigma^z_{j+1}$ and the quartic term $\hat\sigma^z_{j-1}\hat\sigma^z_{j+1}$. A search over Pauli strings on up to five neighboring sites, at $N=10$ and $12$, finds only $\hat Q_1$ and the Hamiltonian $\hat H_{\rm ht}$ (Appendix~\ref{app:methods}). Table~\ref{tab:rstat} gives the mean gap ratio $\langle r\rangle$, the average over the spectrum of the smaller of two consecutive level spacings divided by the larger [Eq.~\eqref{eq:r-ratio}], at $\upsilon=\pi/2$ and at $\pi/3$ and $2\pi/3$, which divide the range between the integrable endpoints $\upsilon=0$ and $\pi$ into thirds. At $\pi/3$ and $\pi/2$ it rises with $N$ toward the Wigner--Dyson value $0.531$ of the Gaussian orthogonal ensemble, and at $2\pi/3$ it is close to that value at all three sizes, well above the Poisson value $0.386$. At zero angle the gate is $\hat\sigma^z$, the Hamiltonian is diagonal, and the dynamics is trivially integrable. At angle $\pi$, where the gate is $\hat\sigma^x$ and the circuit is the classical Goldilocks automaton, the Hamiltonian is the Heisenberg antiferromagnet of the domain walls, which is integrable~\cite{bethe_1931}. Our case studies at three angles spread over the range of integrable gates make it plausible that $\hat H_{\rm ht}$ is chaotic everywhere between these endpoints.

\begin{table}[t]
\caption{\label{tab:rstat}The half-turn Hamiltonian has the level statistics of a chaotic system. Mean gap ratio $\langle r\rangle$ of the Hamiltonian on the half-turn family at rotation angle $\upsilon$, over the middle half of the spectrum in sectors of fixed quasimomentum and domain-wall number (Appendix~\ref{app:methods}). At $\pi/2$ the gate is the Hadamard. Parentheses give the statistical error in the last digit.}
\begin{ruledtabular}
\begin{tabular}{cccc}
$\upsilon$ & $N=14$ & $N=16$ & $N=18$\\
\hline
$\pi/3$ & $0.477(5)$ & $0.491(2)$ & $0.509(2)$\\
$\pi/2$ & $0.508(8)$ & $0.521(3)$ & $0.529(2)$\\
$2\pi/3$ & $0.525(5)$ & $0.534(3)$ & $0.529(3)$\\
\end{tabular}
\end{ruledtabular}
\end{table}

The azimuth of the rotation axis does not change the physics. The controls are built from $\hat\sigma^z$, so a rotation about $z$ on one site commutes with every control and only turns the rotation axis on that site. Such rotations remove the azimuth from the circuit and from the Hamiltonian, even when it varies from site to site. On the rotation family the Hamiltonian is therefore $\hat H_{T_6}$, up to this rotation and a rescaling of time by $2\upsilon/\pi$.  The remaining parameter, the rotation angle $\upsilon$, is the Trotter step of Sec.~\ref{sec:clocks}.

\section{\label{sec:clocks}Conservation laws under discretization}

The Hamiltonian of Sec.~\ref{sec:model} and the brickwork circuit come from the same local rule and generate different dynamics. On the rotation family their conservation laws still correspond one to one. The Hamiltonian has $4r-5$ local charges on at most $r\ge2$ neighboring sites, and so does the circuit~\cite{patnaik_paper1_2026}. Each charge of the circuit is its partner in the Hamiltonian, unchanged, rotated on one sublattice, or sheared by a term set by the step (Sec.~\ref{sec:chargemap}).

The circuit has a Hamiltonian of its own, its Floquet Hamiltonian $\hat H_{\rm F}=i\log\hat U$, which reproduces each step exactly. The Hamiltonian $\hat H_{\rm QCA}$ of Eq.~\eqref{eq:Hqca}, whose Trotter steps give the circuit, agrees with it to first order in the step, and Appendix~\ref{app:circuit-ham} gives their difference. Below we compare the charges of $\hat H_{\rm QCA}$ with those of the circuit $\hat U$.

\subsection{\label{sec:trotter}Trotter steps}

The Trotter circuits are products of two layers that do not commute, and their commutator determines how the charges of the circuit differ from those of the Hamiltonian. The first-order Trotter circuits
\begin{align}
  \hat U(\Delta t)=\prod_{j\ \rm odd}e^{-i\Delta t\,\hat h_j}
                      \prod_{j\ \rm even}e^{-i\Delta t\,\hat h_j},
  \qquad 0<\Delta t\le1,
  \label{eq:trotter}
\end{align}
with $\hat h_j$ the local term of Eq.~\eqref{eq:density}, interpolate between the Hamiltonian evolution and the Goldilocks circuit. Terms on one
sublattice commute, so each factor is a layer of single-site gates
$\hat V_0^{\Delta t}=e^{-i\Delta t(\pi/4)\hat\sigma^y}$ applied under the $T_6$ control. At
$\Delta t=1$ the gate is that of Eq.~\eqref{eq:gateV} and $\hat U(1)$ is the Goldilocks circuit; as $\Delta t\to0$ the circuits reproduce
$e^{-i\Delta t\hat H_{T_6}}$. We write $\upsilon=\Delta t\,\pi/2$ for the gate
rotation angle.

The Hamiltonian splits by fermion chain and by gate center. In the Majorana form Eq.~\eqref{eq:Hmaj-main} the on-site term sits at site $j$ and the hop joins $j-1$ to $j+1$, so $\hat H_{T_6}=g(\hat E_{\rm e}+\hat E_{\rm o})$ is two decoupled chains, one on each sublattice, with the chain Hamiltonians $\hat E_s$ of Sec.~\ref{sec:free-ham}. Grouping the terms by the site of their gate gives the layer Hamiltonians
\begin{align}
  \hat H^{(\rm e)}=\sum_{j\ {\rm even}}\hat h_j,\qquad
  \hat H^{(\rm o)}=\sum_{j\ {\rm odd}}\hat h_j,
  \label{eq:layers}
\end{align}
with $\hat H^{(\rm e)}+\hat H^{(\rm o)}=\hat H_{T_6}$, but the layers do not commute. Their commutator determines the corrections of Sec.~\ref{sec:chargemap},
\begin{align}
  i\big[\hat H^{(\rm o)},\hat H^{(\rm e)}\big]
   &=-2g^2\big(\hat S_{\rm e}-\hat S_{\rm o}\big),
  \nonumber\\
  \hat S_s&=[\hat\sigma^x\hat\sigma^y\hat\sigma^z]_s+[\hat\sigma^z\hat\sigma^y\hat\sigma^x]_s,
  \label{eq:layercomm}
\end{align}
exactly.

\subsection{\label{sec:chargemap}Matching the conservation laws of circuit and Hamiltonian}

In the Majorana form the free model splits into a chain on each sublattice. Each local term $\hat h_j$ acts on both. It rotates site $j$, on one chain, and it hops between $j-1$ and $j+1$, on the other. A step of the Hamiltonian applies the rotations and the hops to both chains at once. The brickwork applies them in sequence, and because the two sublattices are updated in different layers, the two chains receive the two operations in opposite orders. That reversal accounts for every difference between the conservation laws of the circuit and of the Hamiltonian. A charge that commutes with the rotations and the hops separately is unaffected by the order and carries over unchanged. A charge that commutes only with their sum acquires one of two corrections. An operator that straddles both chains is rotated by half a gate on one sublattice, which compensates for one chain receiving its rotation before the hop and the other after it. An operator on one chain is sheared, because the two operations on that chain compose to a rotation about a different axis.
Of the fifteen charges on at most five sites, seven carry over unchanged, four are rotated and four are sheared.

\emph{Unchanged.} $\hat Q_1$, the halves of $\hat Q_5$ and the halves of the even-range currents $\hat\jmath_2$ and $\hat\jmath_4$ commute with $\hat U(\Delta t)$ in their bare form. Each commutes with both layers separately, so the order of the layers does not matter to it.

\emph{Rotated.} The halves of the odd-range currents $\hat\jmath_1$ and $\hat\jmath_3$ straddle the two chains and do not commute with the layers separately. A rotation through half the gate angle on one sublattice,
\begin{align}
  \hat W(\upsilon)=\prod_{j\ \rm odd}e^{-i(\upsilon/4)\hat\sigma^y_j},
  \label{eq:Wdress}
\end{align}
compensates for the opposite order of the two chains. The rotated halves $\hat W[\hat\jmath_d]_s\hat W^\dagger$ commute with $\hat U(\Delta t)$ for odd $d$, while the bare commutator $\lVert[\hat\jmath_d,\hat U(\Delta t)]\rVert$ falls only as $\Delta t^{2}$. At the full step the rotated operator is a staggered charge of the circuit; for $d=1$,
$\hat W\hat\jmath_1\hat W^\dagger=\tfrac1{\sqrt2}\big([\hat\sigma^x\hat\sigma^z]-[\hat\sigma^z\hat\sigma^x]
+[\hat\sigma^x\hat\sigma^x]_{\rm e}-[\hat\sigma^x\hat\sigma^x]_{\rm o}
+[\hat\sigma^z\hat\sigma^z]_{\rm e}-[\hat\sigma^z\hat\sigma^z]_{\rm o}\big)$,
and neither the plain part nor the staggered part commutes with the circuit alone. Among the bare currents the brickwork therefore conserves only those of even range. It conserves the odd-range currents in rotated form, which is staggered at the full step.

\emph{Sheared.} The remaining charges are the chain Hamiltonians $\hat E_s$, the conserved energies of the two chains, and the higher chain charges $\hat F_s$. Each acts on one chain, so the order that matters is the order of the two operations within a chain, and a rotation of one sublattice cannot undo it. At each momentum $k$ the on-site layer and the hop each rotate the Nambu spinor through the same angle $\upsilon$, the on-site layer about $\mathbf z$ and the hop about $\mathbf e_{2k}$, with $\mathbf e_k$ of Eq.~\eqref{eq:kernels}. The Hamiltonian generates a rotation about $\mathbf z+\mathbf e_{2k}$, and $(\mathbf z+\mathbf e_{2k})\cdot\tilde{\boldsymbol\sigma}$ is the Bloch matrix of $\hat E_s$. The circuit performs the two rotations one after the other, and two rotations through the same angle $\upsilon$, first about $\mathbf z$ and then about $\mathbf e_{2k}$, compose to a single rotation about an axis proportional to $\mathbf z+\mathbf e_{2k}+\tan(\upsilon/2)\,\mathbf e_{2k}\times\mathbf z$. The extra term is the shear. The vector $\mathbf e_{2k}\times\mathbf z$ points along $x$ with length $\sin 2k$, and the operator whose Bloch matrix is $\sin 2k\,\tilde\sigma^x$ is $\hat S_s$ of Eq.~\eqref{eq:layercomm}, the commutator of the two layers. The size of the shear is the half-angle factor. The Bloch matrix of $\hat F_s$ is that of $\hat E_s$ times $1-2\cos 2k$, so its shear carries the same weight, $\sin 2k-\sin4k$, which is $\hat S_s-\hat S'_s$ with $\hat S'_s=[\hat\sigma^x\hat\sigma^y\hat\sigma^y\hat\sigma^y\hat\sigma^z]_s+[\hat\sigma^z\hat\sigma^y\hat\sigma^y\hat\sigma^y\hat\sigma^x]_s$. The circuit therefore conserves
\begin{align}
  &\hat E_{\rm e}+\tfrac12\tan(\upsilon/2)\,\hat S_{\rm e},
  &&\hat E_{\rm o}-\tfrac12\tan(\upsilon/2)\,\hat S_{\rm o},
  \nonumber\\
  &\hat F_{\rm e}+\tfrac12\tan(\upsilon/2)\,\big(\hat S_{\rm e}-\hat S'_{\rm e}\big),
  &&\hat F_{\rm o}-\tfrac12\tan(\upsilon/2)\,\big(\hat S_{\rm o}-\hat S'_{\rm o}\big)
  \label{eq:tandress}
\end{align}
at every step. The shear term has opposite signs on the two chains, because the two chains receive the on-site layer and the hop in opposite orders. At the full step, $\upsilon=\pi/2$, the shear coefficient $\tfrac12\tan(\upsilon/2)$ is exactly $\tfrac12$. It vanishes linearly as $\Delta t\to0$, so the bare charges return continuously. The leading term $\upsilon/4$ is the first Baker--Campbell--Hausdorff correction, and the tangent sums the whole series in closed form.

The sheared chain energy $\hat E_{\rm e}+\tfrac12\tan(\upsilon/2)\,\hat S_{\rm e}$ is a different operator from $\hat E_{\rm e}$. $\hat E_s$ and $\hat S_s$ are built from different Pauli strings, are orthogonal in the Frobenius inner product, and at $N$ sites both have squared norm $N2^N$. As vectors in the Frobenius inner product, the chain energy conserved by the circuit and the chain energy $\hat E_s$ of the Hamiltonian therefore make an angle whose cosine is
\begin{align}
  \frac{\lVert\hat E_s\rVert}{\sqrt{\lVert\hat E_s\rVert^2+\tfrac14\lVert\hat S_s\rVert^2}}
  =\frac{2}{\sqrt5}=0.894\ldots
  \label{eq:cos}
\end{align}
at the full step, at every $N$. Conjugation by $\hat W$ leaves $\hat E_{\rm e}$ fixed, so the sublattice rotation that the odd-range currents need cannot produce $\hat S_{\rm e}$.

The form of the sheared charges depends on the splitting. The second-order step
$e^{-i(\Delta t/2)\hat H^{(\rm o)}}e^{-i\Delta t\hat H^{(\rm e)}}
e^{-i(\Delta t/2)\hat H^{(\rm o)}}$ is the step of Eq.~\eqref{eq:trotter} conjugated by $\hat A=e^{i(\Delta t/2)\hat H^{(\rm o)}}$, so it conserves the charges of Eq.~\eqref{eq:tandress} conjugated by $\hat A$. These are not of the form $\hat E_{\rm e}+\mu\,\hat S_{\rm e}$, and no coefficient $\mu$ makes such an operator commute with the symmetric step. On rings of $N=8$ and $10$ sites the residual $\lVert[\hat E_{\rm e},\hat U]\rVert_F/\lVert\hat E_{\rm e}\rVert_F$ of the symmetric step is $0.23$ at $\Delta t=1$ and falls about as $\Delta t^3$ to $2.7\times10^{-4}$ at $\Delta t=0.1$. The symmetric scheme approximates the Hamiltonian evolution to higher order in the step, and its exact charges carry a dressing by half an odd layer.

Equation~\eqref{eq:tandress} holds on the ring only. On an open chain $\hat U(\Delta t)$ remains a free-fermion circuit, because the gate and rule criteria of Sec.~\ref{sec:crit-gate} apply term by term, and $\hat E_s$ and $\hat S_s$ remain quadratic in the Majorana operators. The derivation of Eq.~\eqref{eq:tandress}, however, uses the chain momentum, which exists only on the ring. As an example, for the sheared chain energy $\hat Q=\hat E_{\rm e}+\tfrac12\hat S_{\rm e}$ at the full step on a ring of $N=8$ sites, the relative residual $\lVert[\hat Q,\hat U]\rVert_F/\lVert\hat Q\rVert_F$ vanishes on the ring and is about $0.28$ on an open chain whose two end sites carry no gate, where $\hat Q$ keeps only the terms that fit inside the chain. The open chain thus spoils this conservation law at its ends.

\subsection{\label{sec:halfturn}Conservation laws on the half-turn family}

On the half-turn family the correspondence holds at the full step only. At $\Delta t=1$ the half-turn circuit is the rotation circuit conjugated by $\hat Z_{\rm e}$ (Sec.~\ref{sec:branches}), and it conserves every charge of the rotation circuit, conjugated by $\hat Z_{\rm e}$. Away from the full step we take the Hadamard gate, the example of Sec.~\ref{sec:branches}. Its fractional powers $\hat V_{\rm Had}^{\Delta t}$ violate both free-fermion conditions. At $\Delta t=0.5$ the gate has $\varphi\approx0.17$ and $(\beta+\gamma)/\pi\approx0.39$, against the required $0$ and an integer. A search over Pauli strings (Appendix~\ref{app:methods}) finds that the circuit then conserves only $\hat Q_1$ on at most five neighboring sites, and the same holds on at most three sites at $\Delta t=0.9$, $0.75$, $0.25$ and $0.1$.

The circuit has one more symmetry. One-site translation exchanges the two layers of $\hat U(\Delta t)=\hat U_{\rm o}\hat U_{\rm e}$, where $\hat U_{\rm e}$ and $\hat U_{\rm o}$ act on the even and odd sites, so the half-step operator $\hat U_{1/2}=\hat U_{\rm o}\hat\tau$ of Ref.~\cite{patnaik_paper1_2026} commutes with $\hat U(\Delta t)$, and $\hat U_{1/2}^2=\hat U(\Delta t)\,\hat\tau^2$. Resolving $\hat U_{1/2}$ splits each sector of two-site momentum and domain-wall number in two. Reflection combined with complex conjugation and the odd layer is an antiunitary symmetry that squares to one, so the reference is the circular orthogonal ensemble, whose gap ratio equals the Gaussian orthogonal value $0.531$.

Table~\ref{tab:rstat-circ} gives, for the Hadamard example, the mean gap ratio of the eigenphases of $\hat U_{1/2}$ at three fractional steps. It lies between $0.46$ and $0.51$, well above the Poisson value $0.386$, and at $\Delta t=0.75$ it rises with $N$ from $0.47$ to $0.51$, toward the orthogonal value. At $\upsilon=\pi/3$ and $2\pi/3$ the half-turn circuits give $0.45$ to $0.52$ at $\Delta t=0.5$ and $0.75$, for $N=12$ and $14$, and a search over strings on three sites at $\Delta t=0.5$ finds only $\hat Q_1$ at all three angles. Our case studies at three angles and three fractional steps make it plausible that the half-turn circuit is chaotic at every fractional step, with the interacting Hamiltonian of Eq.~\eqref{eq:Hht} as its continuous-time limit.

The rotation family satisfies the free-fermion conditions at every $\Delta t$, since a rotation about an axis in the plane has $\varphi=0$ and $\beta+\gamma=0$ throughout. Its integrability at every step rests on the exact charges of Sec.~\ref{sec:chargemap}, not on level statistics.

\begin{table}[t]
\caption{\label{tab:rstat-circ}In the Hadamard example, fractional Trotter steps of the half-turn circuit have level statistics close to those of a chaotic circuit. Mean gap ratio $\langle r\rangle$ of $\hat U_{1/2}$ at step $\Delta t$, in sectors of two-site momentum and domain-wall number (Appendix~\ref{app:methods}). Parentheses give the statistical error in the last digit.}
\begin{ruledtabular}
\begin{tabular}{cccc}
$\Delta t$ & $N=12$ & $N=14$ & $N=16$\\
\hline
$0.25$ & $0.499(9)$ & $0.499(4)$ & $0.512(1)$\\
$0.5$ & $0.459(9)$ & $0.467(3)$ & $0.476(6)$\\
$0.75$ & $0.469(7)$ & $0.497(5)$ & $0.510(1)$\\
\end{tabular}
\end{ruledtabular}
\end{table}

\section{\label{sec:islands}Islands under a second rule}

Adding a second rule to the Goldilocks rule makes the Hamiltonian interacting, and its charges are no longer conserved. The sectors of certain currents nevertheless fall into islands, groups that the perturbation never connects at any strength. As in the circuit~\cite{patnaik_paper1_2026}, the label of each island is fixed by translation symmetry alone.

\subsection{\label{sec:island-structure}Transitions between charge sectors}

Following the circuit study of Ref.~\cite{patnaik_paper1_2026}, we perturb the free Hamiltonian with the rule $T_1$, $\hat H(\lambda)=\hat H_{T_6}+\lambda\hat H_{T_1}$, where $\hat H_{T_1}=J\sum_j\hat C^{(1)}_j(i\log\hat V)_j$ uses the gate of Eq.~\eqref{eq:gateV} (Appendix~\ref{app:T1}). Up to a rotation about $z$, $\hat H_{T_1}$ is the PXP Hamiltonian of Rydberg chains~\cite{turner_weak_2018}.

A conserved charge $\hat Q$ splits the Hilbert space into sectors, with $\hat\Pi_q$ the projector onto its eigenvalue $q$ and $d_q$ the dimension of that eigenspace. The perturbation couples these
sectors, and as for the circuit in Ref.~\cite{patnaik_paper1_2026} we collect the couplings in the charge transition matrix
\begin{align}
  \mathcal T_{q'q}(\lambda)=\frac{1}{d_q}\big\lVert\hat\Pi_{q'}\,\hat H(\lambda)\,\hat\Pi_q\big\rVert_F^2,
  \label{eq:ctm}
\end{align}
the squared Frobenius norm of the block of $\hat H(\lambda)$ that connects sector $q$ to
sector $q'$, per state of sector $q$. Since $\hat H_{T_6}$ conserves every charge of
Sec.~\ref{sec:charges}, the block $\hat\Pi_{q'}\hat H_{T_6}\hat\Pi_q$ is the zero operator for $q'\neq q$. The off-diagonal entries are therefore $\lambda^2\lVert\hat\Pi_{q'}\hat H_{T_1}\hat\Pi_q\rVert_F^2/d_q$.

\begin{figure}[t]
    \centering
    \includegraphics[width=\columnwidth]{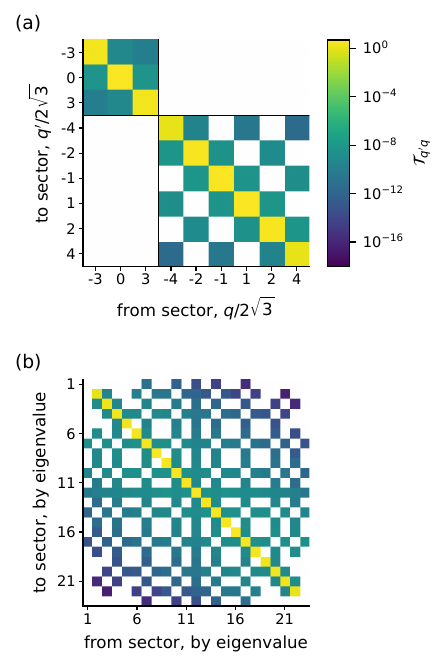}
    \caption{\label{fig:islands}The perturbation splits the sectors of $\hat\jmath_4$ into two islands that it never connects. Charge transition matrices
    $\mathcal T_{q'q}(\lambda)$ of the perturbed Hamiltonian at $N=12$,
    $\lambda=10^{-4}$, on a logarithmic color scale; white entries vanish. (a)~For $\hat\jmath_4$, which forms islands, rows and columns are grouped by island, with the island $q/2\sqrt3\in\{0,\pm3\}$ first, and ordered by $q/2\sqrt3$ within each island. No entry connects the two islands. (b)~For $\hat\jmath_2$, which does not form islands, the $23$ sectors are numbered in order of eigenvalue, and the perturbation joins them into a single connected component.}
\end{figure}

For the density-like charges $\hat Q_1$ and $\hat Q_5$, and for currents such as
$\hat\jmath_2$, the transition matrix is a single connected component [Fig.~\ref{fig:islands}(b)]. For
other currents, $\hat\jmath_4$ among them, the matrix breaks into disconnected groups [Fig.~\ref{fig:islands}(a)]. Sectors linked by nonzero entries, directly or through other sectors, form an island. For example, at $N=12$ the sector $q=0$ of $\hat\jmath_4$ couples only to $\pm q_\star$, with $q_\star=6\sqrt3$, and these three sectors form one island. The other six form a second island.
Which island a state occupies is therefore conserved exactly by $\hat H(\lambda)$, although the current is not. 

\subsection{\label{sec:island-theorem}Which currents form islands}

We say that the current $\hat\jmath_d$ forms islands when its transition matrix has more than one island. Whether it does depends on $N$ and $d$ only through $N'=N/\gcd(d,N)$ and the parity of $d'=d/\gcd(d,N)$.

Every local term of $\hat H_{\rm QCA}$, for either rule, is
a translate of the term at one site, so the one-site translation $\hat\tau$, defined by $\hat\tau\hat\sigma^a_j\hat\tau^{-1}=\hat\sigma^a_{j+1}$ for every Pauli matrix $a=x,y,z$, with
$\hat\tau^N=\hat{\mathbb I}$, commutes with the perturbed Hamiltonian at
every $\lambda$,
\begin{align}
  [\hat H(\lambda),\hat\tau]=0.
  \label{eq:Tsym}
\end{align}
We write $e^{2\pi iK/N}$ for the eigenvalues of $\hat\tau$, with
$K\in\{0,\dots,N-1\}$ the total quasimomentum.

When $N'$ is an odd prime power $p^{\,b}$, every eigenvalue $q$ of $\hat\jmath_d$ carries an island index $\Phi_d(q)$, an integer from $0$ to $p-1$, and we write $c$ for its value. Reference~\cite{patnaik_paper1_2026} constructs $\Phi_d$ from the momentum occupations of Sec.~\ref{sec:charges} and proves two facts. Appendix~\ref{app:islands} restates the definition. For even $d'$ the eigenvalue $q$ fixes $\Phi_d$. For odd $d'$ it fixes $\Phi_d$ only up to sign, as $\Phi_d$ or $p-\Phi_d$. An index modulo $p^2$, or a higher power of $p$, has neither property.

The island rule states that under $\hat H(\lambda)$ the current $\hat\jmath_d$ forms islands if
\begin{align}
  N'=\frac{N}{\gcd(d,N)}=p^{\,b},\qquad p\ \text{an odd prime}.
  \label{eq:rule}
\end{align}
When Eq.~\eqref{eq:rule} holds, the perturbation never connects two eigenvalues of $\hat\jmath_d$ with different index for even $d'$, or with different index pairs $c$, $p-c$ for odd $d'$. Each index value, or each pair for odd $d'$, therefore contains at least one island, and the number of islands obeys
\begin{align}
  \text{number of islands}\ \ge\ 
  \begin{cases}
    p, & d'\ \text{even},\\[2pt]
    \tfrac12(p+1), & d'\ \text{odd},
  \end{cases}
  \label{eq:count}
\end{align}
The bound is a lower bound because conserved quantities of a particular perturbation beyond translation can split an index value further. For $\hat H(\lambda)$ the bound is reached in every test case of Table~\ref{tab:islands}. Each island lies within one eigenspace of $\hat\tau^{\,h}$, with
\begin{align}
  h=\frac{d'N}{p}=d\,p^{\,b-1}
  \label{eq:tdef}
\end{align}
and $(\hat\tau^{\,h})^p=\hat{\mathbb I}$. We call the eigenspace on which $\hat\tau^{\,h}$ has the eigenvalue $\omega^{-c}$, with $\omega=e^{2\pi i/p}$, the translation sector $c$. For odd $d'$ an island with $c\neq0$ lies instead within the folded pair of translation sectors $c$ and $p-c$. The translation sector $c$ has dimension
\begin{align}
  D_c=\frac1p\sum_{s=0}^{p-1}\omega^{cs}\,2^{\gcd(sh,\,N)},
  \label{eq:dims}
\end{align}
with $\gcd(0,N)\equiv N$, and for odd $d'$ the folded pair $c$, $p-c$, $c\neq0$, has dimension $2D_c$. We write $\mathcal I_c$ for the island of index $c$ and $\mathcal I_{\pm c}$ for a folded island. At $N=12$ the islands of $\hat\jmath_4$ are $\mathcal I_0$ and $\mathcal I_{\pm1}$.

When $N'$ is not an odd prime power, no island index exists~\cite{patnaik_paper1_2026}. In the test cases of Table~\ref{tab:islands}, at $N\le15$, the transition matrix is then connected.

The island rule, Eq.~\eqref{eq:rule}, follows from an operator identity. With $\Phi_d(\hat\jmath_d)$ the operator that takes the value $\Phi_d(q)$ on the eigenspace of $\hat\jmath_d$ with eigenvalue $q$, the identity takes one form for even $d'$,
\begin{align}
  \exp\!\Big(-\tfrac{2\pi i}{p}\Phi_d(\hat\jmath_d)\Big)=\hat\tau^{\,h},
  \label{eq:id-evendp}
\end{align}
and for odd $d'$,
\begin{align}
  \cos\!\Big(\tfrac{2\pi}{p}\Phi_d(\hat\jmath_d)\Big)
  =\tfrac12\big(\hat\tau^{\,h}+\hat\tau^{-h}\big).
  \label{eq:id-odddp}
\end{align}
Equation~\eqref{eq:id-evendp} writes a function of $\hat\jmath_d$ as a
power of $\hat\tau$. By Eq.~\eqref{eq:Tsym}, $\hat\tau^{\,h}$ commutes with
$\hat H(\lambda)$, so every matrix element of $\hat H(\lambda)$ between
eigenstates with different indices vanishes, at every $\lambda$. The identity uses only the free-fermion currents and translation, so the same islands hold for every evolution that commutes with $\hat\tau^{\,h}$, Hamiltonian or circuit. For odd $d'$ only
Eq.~\eqref{eq:id-odddp} holds. It determines only the index pair, so the translation sectors $c$ and $p-c$ fall into a single folded island, which gives the
second case of Eq.~\eqref{eq:count}. On the eigenstates of $\hat\tau^{\,h}$, Eqs.~\eqref{eq:id-evendp} and \eqref{eq:id-odddp} make the island index an invertible function of the total quasimomentum modulo $p$, up to sign for odd $d'$.

The projector onto index $c$ is
\begin{align}
  \hat P_c=\frac1p\sum_{s=0}^{p-1}\omega^{\,cs}\,\hat\tau^{\,hs}.
  \label{eq:islproj}
\end{align}
Equation~\eqref{eq:dims} follows from Eq.~\eqref{eq:islproj}, with $D_c=\mathrm{Tr}\,\hat P_c$, since
$\mathrm{Tr}\,\hat\tau^{\,sh}=2^{\gcd(sh,N)}$ counts the computational
basis strings that are periodic with period $\gcd(sh,N)$.

The exponent $b$ does not appear in Eq.~\eqref{eq:count}, because only
the quasimomentum modulo $p$ is fixed. When $N$ is an odd prime power, $N'$ is an odd prime power for
every $d$, so every current $\hat\jmath_d$ forms islands. A brickwork circuit, invariant under two-site translations, needs $N$ even, so its $N$ cannot be an odd prime power. The Hamiltonian, invariant under one-site translations, is defined on these rings. At $N=9$, for example, there are two islands for odd $d'$ and three for even $d'$.

Table~\ref{tab:islands} lists the island counts in test cases at $N=9$ to $15$. As an example, the first row, $(N,d)=(9,1)$, has $N'=9$, $p=3$ and odd $d'$, so Eq.~\eqref{eq:count} gives at least two islands, and two are observed. An index taken modulo $9$ instead of modulo $3$ would give five. At $(12,3)$, with $N'=4$, the transition matrix is connected, as the rule requires for even $N'$.

\begin{table}[t]
\centering
\caption{\label{tab:islands}The island rule gives the number of islands of every current tested. For each $(N,d)$: $N'=N/\gcd(d,N)$, the reduced range $d'$, the prime $p$ when $N'=p^{\,b}$, the number of islands observed in the transition matrix, which equals the bound of Eq.~\eqref{eq:count} in every case, and the island dimensions, which agree with Eq.~\eqref{eq:dims}. A dash marks $N'$ that is not an odd prime power, for which the transition matrix is a single connected component of dimension $2^N$.}
\begin{ruledtabular}
\begin{tabular}{ccccccl}
$N$ & $d$ & $N'$ & $d'$ & $p$ & islands & island dimensions \\
\hline
 9 & 1 & 9 & 1 & 3 & 2 & $176,\ 336$ \\
 9 & 2 & 9 & 2 & 3 & 3 & $176,\ 168,\ 168$ \\
 9 & 3 & 3 & 1 & 3 & 2 & $176,\ 336$ \\
 9 & 4 & 9 & 4 & 3 & 3 & $176,\ 168,\ 168$ \\
10 & 1 & 10& 1 & -- & 1 & $1024$ \\
10 & 2 & 5 & 1 & 5 & 3 & $208,\ 408,\ 408$ \\
10 & 3 & 10& 3 & -- & 1 & $1024$ \\
10 & 4 & 5 & 2 & 5 & 5 & $208,\ 204,\ 204,\ 204,\ 204$ \\
10 & 5 & 2 & 1 & -- & 1 & $1024$ \\
12 & 2 & 6 & 1 & -- & 1 & $4096$ \\
12 & 3 & 4 & 1 & -- & 1 & $4096$ \\
12 & 4 & 3 & 1 & 3 & 2 & $1376,\ 2720$ \\
12 & 6 & 2 & 1 & -- & 1 & $4096$ \\
12 & 8 & 3 & 2 & 3 & 3 & $1376,\ 1360,\ 1360$ \\
14 & 2 & 7 & 1 & 7 & 4 & $2344,\ 4680,\ 4680,\ 4680$ \\
14 & 4 & 7 & 2 & 7 & 7 & $2344,\ 2340\ (\times6)$ \\
14 & 6 & 7 & 3 & 7 & 4 & $2344,\ 4680,\ 4680,\ 4680$ \\
15 & 1 & 15 & 1 & -- & 1 & $32768$ \\
15 & 3 & 5 & 1 & 5 & 3 & $6560,\ 13104,\ 13104$ \\
15 & 5 & 3 & 1 & 3 & 2 & $10944,\ 21824$ \\
\end{tabular}
\end{ruledtabular}
\end{table}

\subsection{\label{sec:confined}Exactness, interleaving and current-free islands}

Three properties of the islands shape the dynamics of Sec.~\ref{sec:dynamics}: they are exact at every perturbation strength, they interleave in the spectrum of the current, and some carry no net current, so the mean current cannot reveal these islands. The islands are exact at every perturbation strength, including $\lambda=1$, where the perturbation is comparable to $\hat H_{T_6}$ and the spectrum has lost its free-fermion structure. The islands interleave in the spectrum of the current. For example, at $N=12$ the eigenvalues $0$ and $\pm6\sqrt3$ of $\hat\jmath_4$ form one island and the six others the second (Appendix~\ref{app:isl-num}), so Fig.~\ref{fig:islands}(a) shows the islands as separate blocks only once its rows and columns are grouped by island. The folded islands and the island with index zero do not carry any net current,
$\mathrm{Tr}(\hat P_c\,\hat\jmath_d\,\hat P_c)=0$ exactly, while the
unfolded islands of an even-$d'$ current carry equal and opposite traces. Spatial reflection, which takes site $j$ to $-j$, maps $\hat\tau$ to $\hat\tau^{-1}$ and $\hat\jmath_d$ to $-\hat\jmath_d$, so by Eq.~\eqref{eq:islproj} it maps $\hat P_c$ to $\hat P_{p-c}$ and $\mathrm{Tr}(\hat P_c\,\hat\jmath_d\,\hat P_c)=-\mathrm{Tr}(\hat P_{p-c}\,\hat\jmath_d\,\hat P_{p-c})$. For example, at $N=12$ the islands $c=\pm1$ of $\hat\jmath_8$ carry
$\mathrm{Tr}(\hat P_{\pm1}\hat\jmath_8\hat P_{\pm1})=\mp128\sqrt3\approx\mp221.7$, summing
to zero.

\section{\label{sec:dynamics}Dynamics inside an island}

The island index is conserved, so the perturbed dynamics never leaves an
island. The infinite-temperature autocorrelator under $\hat H(\lambda)$ shows how much of each charge remains. The out-of-time-ordered correlator, resolved by island, shows how far operators spread, and the level spacings show whether the spectrum is chaotic.

\subsection{\label{sec:autocorr}Infinite-temperature autocorrelators}

Under the perturbation the charges of Table~\ref{tab:plateaus} decay in three steps to finite plateaus. The infinite-temperature autocorrelator and its time average are
\begin{align}
  C_{\hat Q}(t)&=\frac{\operatorname{Tr}\!\big[\hat Q(t)\hat Q\big]}{\operatorname{Tr}\!\big[\hat Q^2\big]},
  \quad \hat Q(t)=e^{i\hat H(\lambda)t}\hat Q\,e^{-i\hat H(\lambda)t},
  \label{eq:autocorr}\\
  \bar C_{\hat Q}&=\lim_{t_{\rm max}\to\infty}\frac1{t_{\rm max}}\!\int_0^{t_{\rm max}}\! C_{\hat Q}(t)\,dt .
  \label{eq:autocorr-avg}
\end{align}
The Mazur bound \cite{mazur_1969,suzuki_1971} sets a lower bound on the plateau,
\begin{align}
  \bar C_{\hat Q}\ \ge\ \sum_m\frac{\lvert(\hat Q,\hat I_m)\rvert^2}{(\hat Q,\hat Q)(\hat I_m,\hat I_m)},
  \quad (\hat A,\hat B)=\frac1D\operatorname{Tr}\!\big(\hat A^\dagger\hat B\big),
  \label{eq:mazur}
\end{align}
the overlap of $\hat Q$ with an orthogonal set of conserved quantities
$\{\hat I_m\}$, with $D=2^N$. 

\begin{figure}[t]
  \centering
  \includegraphics[width=\linewidth]{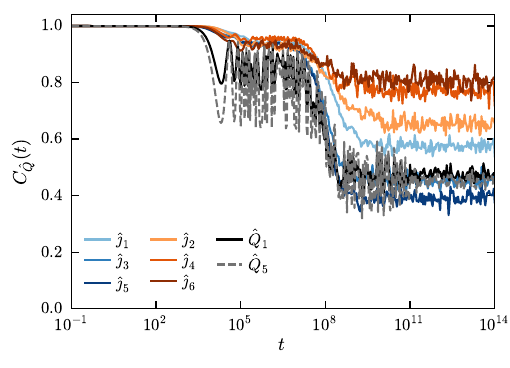}
  \caption{\label{fig:autocorr}The charges decay in steps to finite plateaus. Infinite-temperature autocorrelator
  $C_{\hat Q}(t)$ under $\hat H(\lambda)$ at $N=12$, $\lambda=10^{-4}$. The odd-range currents are blue and the even-range currents orange, darker for longer range. The density-like charges $\hat Q_1$ and $\hat Q_5$ begin to decay first. The curves drop in two large steps, near $t=1/\lambda$ and $1/\lambda^2$, drift by a few hundredths near $1/\lambda^3$, and level off at plateaus. The plateaus of the odd-range currents decrease with the range. Averaged over $10^{11}\le t\le10^{14}$, the curves agree with the plateaus of Table~\ref{tab:plateaus} to within $0.002$.}
\end{figure}

As an example, Fig.~\ref{fig:autocorr} shows the autocorrelators at $N=12$, a ring on which $\hat\jmath_4$ and $\hat\jmath_8$ form islands, and at
$\lambda=10^{-4}$, small enough to separate the steps of the decay in time. The island projectors and the bare momentum projectors account for only a small part of the plateau. The island projectors contribute at most $7\times10^{-4}$ to the Mazur bound of any current, and exactly zero for the folded currents
whose island traces vanish (Sec.~\ref{sec:confined}); the bare momentum
projectors contribute below $10^{-4}$ for every charge, three orders of
magnitude below the plateaus.  Resolved by the total quasimomentum $K$ at $N=12$, the diagonal ensemble shows which sectors carry the plateau. The even-range currents plateau at exactly zero at $K=0$ and $K=N/2$ and keep most of their weight in the other ten sectors (Table~\ref{tab:plateaus}). Their unresolved plateau therefore averages two sectors that decay completely with ten whose plateaus lie between $0.76$ and $0.96$. The odd-range currents keep a small plateau at $K=0$ and $N/2$, and the density-like charges do not vanish in any sector.

Spatial reflection $\hat R$ and the operator $\hat{\mathcal Z}=\prod_j\hat\sigma^z_j$ explain the exceptional sectors. Reflection commutes with $\hat H(\lambda)$, with $\hat R\hat\jmath_d\hat R^{-1}=-\hat\jmath_d$ and $\hat R\hat Q\hat R^{-1}=+\hat Q$ for the density-like charges. It takes $K$ to $-K$, so it acts within a momentum sector only at $K=0$ and $K=N/2$, and there a level of definite reflection parity does not give a current any diagonal weight. The operator $\hat{\mathcal Z}$ anticommutes with $\hat H_{T_6}$ and with $\hat H_{T_1}$, since every term of both carries exactly one $\hat\sigma^y$. The spectrum of $\hat H(\lambda)$ is therefore symmetric about zero at every $\lambda$, and each sector of $K$ and reflection parity holds at least $\lvert n_+-n_-\rvert$ exact zero modes, with $n_\pm$ the dimensions of its $\hat{\mathcal Z}=\pm1$ subspaces. For example, at $N=12$ the two reflection parities together hold $32$ zero modes in each of the sectors $K=0$ and $N/2$, and at $\lambda=10^{-3}$ the zero-energy level is the only degenerate level in either sector. Other sectors also hold exact zero modes. In both sectors the zero modes of opposite reflection parity lie in opposite $\hat{\mathcal Z}$ subspaces. Since $\hat{\mathcal Z}\hat\jmath_d\hat{\mathcal Z}=(-1)^d\hat\jmath_d$, the odd-range currents connect them, and this level carries the whole odd-range plateau in the two sectors, $0.13$ and $0.14$ for $\hat\jmath_1$. The even-range currents commute with $\hat{\mathcal Z}$ and cannot connect them, so their plateau vanishes.

In the other ten sectors reflection relates distinct momenta and does not constrain the diagonal, so the two symmetries do not account for the plateaus there. Those plateaus do not change between $\lambda=10^{-3}$ and $10^{-2}$. Degenerate perturbation theory in a finite spectrum predicts this, since as $\lambda\to0$ the eigenstates of $\hat H(\lambda)$ converge to a fixed basis inside the degenerate levels of $\hat H_{T_6}$. The plateaus of Table~\ref{tab:plateaus} are exact diagonal-ensemble values, $\sum_E\lVert\hat\Pi_E\hat Q\hat\Pi_E\rVert_F^2/\mathrm{Tr}\,\hat Q^2$ with levels closer than $10^{-10}$ treated as degenerate, at $\lambda=10^{-3}$, and the curves of Fig.~\ref{fig:autocorr} level off close to them. At $N=8$ and $10$ the plateaus differ from those at $N=12$ by up to $0.24$ (Table~\ref{tab:plateausN}), and those of the odd-range currents fall as $N$ grows. At $N=8$, $10$ and $12$ the odd-$d$ plateaus fall with $d$, and at $N=12$ the density-like charges lie with the lowest odd-range currents. At $N=10$ and $12$ the even-range currents keep more of their weight than the odd-range ones. All plateaus here are long-time values on a ring of fixed $N$, with $t\to\infty$ taken first, as for the circuit in Ref.~\cite{patnaik_paper1_2026}.  

\begin{table*}[t]
\caption{\label{tab:plateaus}Every charge keeps a finite plateau, and the currents change at first order only through the part of the perturbation that breaks fermion parity. Charges of $\hat H_{T_6}$ at $N=12$. The plateau is the diagonal-ensemble value of $\bar C_{\hat Q}$ at $\lambda=10^{-3}$, in the full space, over the ten momentum sectors with $K\neq0,N/2$, and in the sectors $K=0$ and $N/2$. The first-order ratio $\lVert[\hat H_{T_1}^{\rm res},\hat Q]\rVert_F/\lVert[\hat H_{T_1},\hat Q]\rVert_F$ is given for $\hat H_{T_1}$ and for its even and odd parts under fermion parity (Appendix~\ref{app:T1}).}
\begin{ruledtabular}
\begin{tabular}{ccccccc}
charge & plateau & plateau, $K\neq0,N/2$ & plateau, $K=0,N/2$ & ratio & even part & odd part\\
\hline
$\hat\jmath_1$ & 0.576 & 0.63--0.70 & 0.13, 0.14 & 0.18 & 0 & 0.18\\
$\hat\jmath_2$ & 0.652 & 0.76--0.82 & 0, 0 & 0.12 & 0 & 0.12\\
$\hat\jmath_3$ & 0.454 & 0.47--0.58 & 0.15, 0.12 & 0.19 & 0 & 0.19\\
$\hat\jmath_4$ & 0.770 & 0.82--0.92 & 0, 0 & 0.13 & 0 & 0.13\\
$\hat\jmath_5$ & 0.391 & 0.44--0.47 & 0.13, 0.12 & 0.19 & 0 & 0.19\\
$\hat\jmath_6$ & 0.804 & 0.82--0.96 & 0, 0 & 0.14 & 0 & 0.14\\
$\hat Q_1$ & 0.475 & 0.39--0.56 & 0.45, 0.43 & 0.32 & 0.29 & 0.13\\
$\hat Q_5$ & 0.453 & 0.40--0.48 & 0.54, 0.45 & 0.48 & 0.47 & 0.11\\
\end{tabular}
\end{ruledtabular}
\end{table*}

The three steps lie near $t=1/\lambda$, $1/\lambda^2$ and $1/\lambda^3$, set by the first-, second- and third-order splittings of the degenerate levels. At $\lambda=10^{-3}$ the first two steps come ten and a hundred times earlier than at $\lambda=10^{-4}$. The density-like charges change most in the first step. In Fig.~\ref{fig:autocorr} the minimum of $C_{\hat Q}$ over $t\le10/\lambda$ lies $0.22$ and $0.36$ below one for $\hat Q_1$ and $\hat Q_5$, and $0.04$ to $0.09$ below one for the currents. The currents $\hat\jmath_1$ to $\hat\jmath_5$ lose most of their weight in the second step, and in the third the curves drift by a few hundredths. The even part of $\hat H_{T_1}$ conserves every current (Appendix~\ref{app:T1}), so the currents change at first order only through the odd part. Reference~\cite{patnaik_paper1_2026} measures how strongly the perturbation changes each charge at first order in the circuit by a first-order ratio. For the Hamiltonian this ratio is $\lVert[\hat H_{T_1}^{\rm res},\hat Q]\rVert_F/\lVert[\hat H_{T_1},\hat Q]\rVert_F$, where $\hat H_{T_1}^{\rm res}$ is the part of $\hat H_{T_1}$ inside the degenerate levels of $\hat H_{T_6}$, taken in each of $N$ momentum sectors where the circuit has $N/2$. The ratio is $0.12$ to $0.19$ for the currents and $0.32$ and $0.48$ for the density-like charges (Table~\ref{tab:plateaus}), and it ranks the losses of the first step, from $\hat Q_5$ through $\hat Q_1$ to the currents.

The first-order response of the Hamiltonian differs from that of the circuit. In the circuit of Ref.~\cite{patnaik_paper1_2026} the eigenmodes of the free step mix the momenta $k$ and $k+\pi$, so the free part of the rule perturbation acts within degenerate levels and rotates $\hat Q_1$ and $\hat Q_5$ at first order. In $\hat H_{T_6}$ the eigenmodes are plane waves. The even part of $\hat H_{T_1}$, which is free, then acts within a degenerate level only through the zero modes at $k=\pm\pi/2$. Its share of the resonant part of $\hat H_{T_1}$ is $\sqrt{2/N}$ for even $N$, $0.41$ at $N=12$. For odd $N$ the momentum grids contain no mode at $k=\pm\pi/2$, and the share is zero. Under the even part alone, $\hat Q_1$ and $\hat Q_5$ oscillate at the single frequency $\lambda\pi/2$ about a fixed value and do not decay, while $\hat\jmath_2$ is conserved exactly. The decay of Fig.~\ref{fig:autocorr} needs the odd part.

\subsection{\label{sec:otoc}Out-of-time-ordered correlators}

We probe operator spreading with the infinite-temperature squared commutator,
resolved on the islands of Sec.~\ref{sec:islands},
\begin{align}
  \mathcal C_{c}(t)=\frac{1}{D_{c}}\operatorname{Tr}\!\Big(\hat P_{c}\,
   [\hat A(t),\hat B]^\dagger[\hat A(t),\hat B]\Big),
  \label{eq:otoc}
\end{align}
with $\hat A(t)=e^{i\hat H(\lambda)t}\hat A\,e^{-i\hat H(\lambda)t}$, where
The projector onto island $c$ of a current that forms islands is the sum of $\hat\Pi_q$ over the eigenvalues $q$ in the island. It equals $\hat P_c$ of Eq.~\eqref{eq:islproj}, or $\hat P_c+\hat P_{-c}$ for a folded island, and below we write $\hat P_c$ for it and $D_c$ for its trace. The probes are $\hat A=\hat\sigma^z_0$ and $\hat B=\hat\sigma^z_{N/2}$, on opposite sides of the ring. They enter either as the full operators, with only the trace
restricted, or as their projections $\hat P_{c}\hat A\hat P_{c}$,
$\hat P_{c}\hat B\hat P_{c}$ into the island. For unitary probes
Eq.~\eqref{eq:otoc} equals $2\,\mathrm{Re}\,[1-F_{AB}(t)]$, with
$F_{AB}(t)=D_c^{-1}\operatorname{Tr}[\hat P_c\hat A^\dagger(t)\hat B^\dagger\hat A(t)\hat B]$
the four-point correlator, so full scrambling, $F_{AB}\to0$, sends
$\mathcal C_{c}\to2$.

\begin{figure*}[t]
  \centering
  \includegraphics[width=\textwidth]{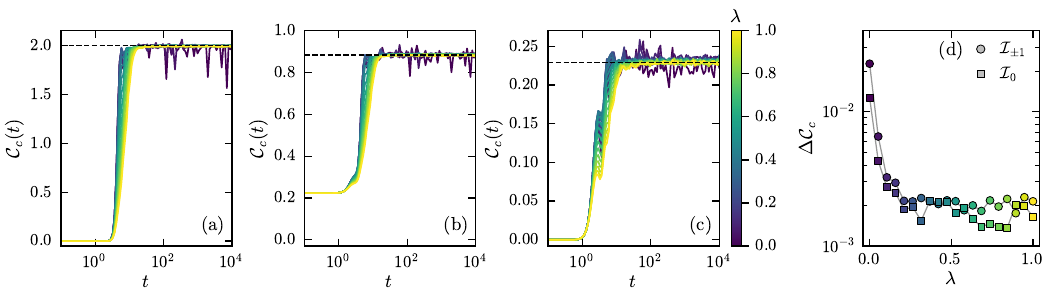}
  \caption{\label{fig:otoc}Inside an island the squared commutator reaches the Haar value of that island. Island-resolved squared commutator $\mathcal C_{c}(t)$
  under $\hat H(\lambda)$ at $N=12$ and infinite temperature, colored by
  $\lambda$, for $\lambda=k/19$ with $k=0,\dots,19$. Dashed lines mark the late-time plateaus, $2$ in (a) and the values of Table~\ref{tab:otoc} in (b) and (c). (a)~Full probes, with plateau $2$ at every $\lambda$. (b),(c)~Probes projected into the folded island $\mathcal I_{\pm1}$ ($D_{c}=2720$) and the island $\mathcal I_0$
  ($D_{c}=1376$) of $\hat\jmath_4$. The plateau drops to the Haar value of the island, and in (b) the projected probes do not commute at $t=0$. (d)~Standard deviation $\Delta\mathcal C_c$ of $\mathcal C_c(t)$ over $10^2\le t\le10^4$ in the two islands. The probes are $\hat\sigma^z_0$ and $\hat\sigma^z_{N/2}$.}
\end{figure*}

With the probes kept full [Fig.~\ref{fig:otoc}(a)], the correlator stays at zero until $t\approx3$, rises, and reaches a plateau at $2$. Restricting the trace to an island does not change the plateau. The perturbation slows the rise. The correlator reaches $90\%$ of its plateau near $t=5$ at $\lambda=0$ and near $t=12$ at $\lambda=1$. The projected correlators of Fig.~\ref{fig:otoc}(b,c) rise on a similar time scale.

Projecting the probes into a single island of $\hat\jmath_4$ lowers the plateau
below $2$ [Fig.~\ref{fig:otoc}(b,c)]. The folded island $\mathcal I_{\pm1}$, of dimension $D_{c}=2720$,
plateaus near $0.9$; the island $\mathcal I_0$, of dimension $D_{c}=1376$, near $0.23$. In (b) $\mathcal C_c(0)=0.22$, because the projected probes do not commute at $t=0$. A single translation sector is invariant under $\hat\tau^{\,h}$, so the projection of $\hat\sigma^z_j$ into it equals the projection of the average of $\hat\sigma^z$ over the sites $j+sh$ with $s=0,\dots,p-1$, which is diagonal in the computational basis. In $\mathcal I_0$ the two projected probes are therefore diagonal and commute, and $\mathcal C_c(0)=0$ in (c). The folded island $\mathcal I_{\pm1}$ combines the translation sectors $1$ and $2$. There the projected probes also connect the two sectors, and these off-diagonal parts do not commute. 

For traceless projected probes the Haar average over an island of dimension
$D_{c}$ is $\mathcal C^{\rm Haar}_{c}=2D_c^2\,\big[\operatorname{Tr}(\hat A_c^\dagger\hat A_c)/D_c\big]\big[\operatorname{Tr}(\hat B_c^\dagger\hat B_c)/D_c\big]/(D_c^2-1)$, with $\hat A_c=\hat P_c\hat A\hat P_c$ and $\hat B_c=\hat P_c\hat B\hat P_c$ the projected probes, which reduces to $2$ when no island is imposed. It follows from the four-point Haar average of Ref.~\cite{roberts_chaos_2017}. Conservation laws can shift the late-time value away from the Haar value, by an amount that falls only as a power of the system size~\cite{rakovszky_diffusive_2018,huang_finite_2019}. For the probes $\hat\sigma^z_0$ and $\hat\sigma^z_{N/2}$ at $N=12$, $\mathrm{Tr}(\hat A_c^\dagger\hat A_c)/D_c$ is $0.339$ in $\mathcal I_0$ and $0.665$ in $\mathcal I_{\pm1}$, close to $D_c/D$, so $\mathcal C^{\rm Haar}_c$ is close to $2(D_c/D)^2$. At $\lambda=1$ every plateau of Table~\ref{tab:otoc}, including those of the single translation sectors of $\hat\jmath_8$, lies within $0.4\%$ of its Haar value. At $\lambda=0$ the curves level off at $0.877$ and $0.221$. The plateau therefore measures the dimension of the island, which is the same at every $\lambda$.

At $\lambda=0$ the current is conserved and the in-island dynamics is the free-fermion evolution of Sec.~\ref{sec:free-ham}, and the curves keep fluctuating about the plateau. Under the free evolution the squared commutator of these string-carrying probes already approaches its plateau, as in the transverse-field Ising chain~\cite{lin_motrunich_2018}. The perturbation shows up in the fluctuations about the plateau, which fall as $\lambda$ grows. Figure~\ref{fig:otoc}(d) shows the standard deviation $\Delta\mathcal C_c$ of $\mathcal C_c(t)$ over $10^2\le t\le10^4$. It falls by an order of magnitude between $\lambda=0$ and $\lambda\approx0.1$, the strength above which the level statistics of Sec.~\ref{sec:lss} are chaotic, and then stays near $0.002$. At $\lambda=1$ the curve in $\mathcal I_{\pm1}$ is still settling between $t=10$ and $10^2$, with standard deviation $0.027$.

\begin{table}[t]
\caption{\label{tab:otoc}At $\lambda=1$ the squared commutator in every island reaches its Haar value. Late-time plateau of the squared commutator, Eq.~\eqref{eq:otoc}, with both probes projected into one island, at $N=12$ and $\lambda=1$, the mean and standard deviation of $\mathcal C_c(t)$ over $10^2\le t\le10^4$, and the Haar value $\mathcal C^{\rm Haar}_c$ for the probes $\hat\sigma^z_0$ and $\hat\sigma^z_{N/2}$.}
\begin{ruledtabular}
\begin{tabular}{ccccc}
current & island & $D_c$ & plateau & $\mathcal C^{\rm Haar}_c$\\
\hline
$\hat\jmath_4$ & $\mathcal I_0$ & $1376$ & $0.229\pm0.002$ & $0.229$\\
$\hat\jmath_4$ & $\mathcal I_{\pm1}$ & $2720$ & $0.882\pm0.002$ & $0.885$\\
$\hat\jmath_8$ & $\mathcal I_0$ & $1376$ & $0.229\pm0.002$ & $0.229$\\
$\hat\jmath_8$ & $\mathcal I_{+1}$ & $1360$ & $0.218\pm0.001$ & $0.219$\\
$\hat\jmath_8$ & $\mathcal I_{-1}$ & $1360$ & $0.218\pm0.001$ & $0.219$\\
\end{tabular}
\end{ruledtabular}
\end{table}
\subsection{\label{sec:lss}Level statistics}

The island index is conserved exactly. Level-spacing statistics test whether the islands carry any symmetry beyond the translation from which the index is built. The autocorrelator and the squared commutator cannot test this. A
chaotic spectrum within a single symmetry sector follows the Wigner--Dyson form of
random-matrix theory \cite{bohigas_characterization_1984}, while a spectrum that
superposes several independent sectors loses level repulsion and approaches the
Poisson form \cite{berry_level_1977,berry_robnik_1984}. If resolving a label moves
the statistics from Poisson toward Wigner--Dyson, that label is a good quantum
number that was previously left unresolved.

We use the mean gap ratio of Sec.~\ref{sec:branches} \cite{oganesyan_localization_2007,
atas_distribution_2013},
\begin{align}
  \langle r\rangle=\Big\langle\frac{\min(\delta_n,\delta_{n+1})}{\max(\delta_n,\delta_{n+1})}\Big\rangle,
  \quad \delta_n=E_{n+1}-E_n,
  \label{eq:r-ratio}
\end{align}
which does not require unfolding and takes the values $\langle r\rangle\approx0.386$ for
Poisson and $\langle r\rangle\approx0.531$ for the Gaussian orthogonal ensemble.

We work at $N=17$, a prime ring. For prime $N$ one has $N'=N$ for every $d$, so $p=N$, and by Eq.~\eqref{eq:id-evendp} the island index and the total quasimomentum determine each other. Resolving the index is then the same operation as resolving momentum,
so the comparison tests whether translation is the only symmetry left unresolved in the pooled spectrum. We resolve by the translation sector of Sec.~\ref{sec:island-theorem}, which for odd $d'$ is finer than the folded islands. The two translation sectors $c$ and $p-c$ of a folded island carry identical spectra, and resolving by $c$ removes those exact degeneracies.

The pooled spectrum gives $\langle r\rangle\approx0.39$ at every
$\lambda$, the Poisson value a superposition of independent sectors
produces. The sectors $K$ and $-K$ have identical spectra, so the pooled spectrum contains each pair once and superposes nine sectors. The resolved sectors give $0.526$--$0.545$ at $\lambda=1$, with mean $0.533$, close to the Gaussian orthogonal value. The spread reflects a statistical error of about $0.005$ per sector.  The
resolved curves cross over near $\lambda\approx0.1$.

\begin{figure*}[t]
  \centering
  \begin{subfigure}[b]{0.48\textwidth}
    \centering
    \includegraphics[width=\linewidth]{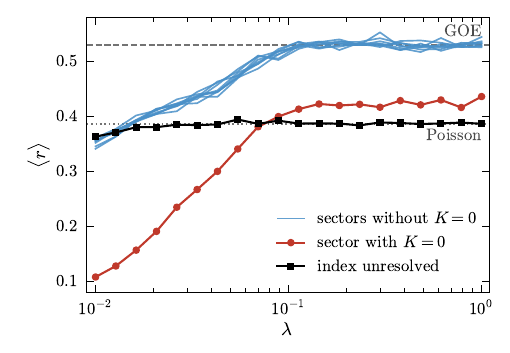}
    \caption{}
    \label{fig:lss_mean}
  \end{subfigure}\hfill
  \begin{subfigure}[b]{0.48\textwidth}
    \centering
    \includegraphics[width=\linewidth]{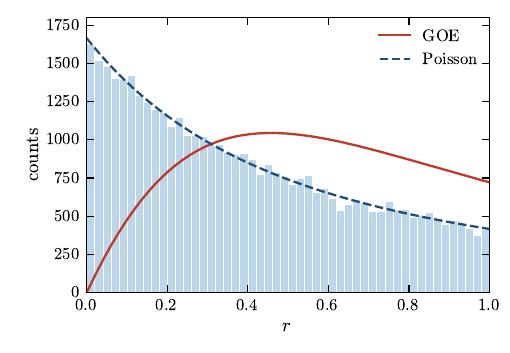}
    \caption{}
    \label{fig:lss_unresolved}
  \end{subfigure}

  \vspace{0.3cm} 

  \begin{subfigure}[b]{0.48\textwidth}
    \centering
    \includegraphics[width=\linewidth]{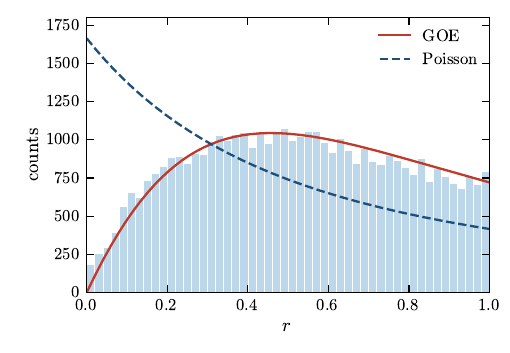}
    \caption{}
    \label{fig:lss_resolved_no_k0}
  \end{subfigure}\hfill
  \begin{subfigure}[b]{0.48\textwidth}
    \centering
    \includegraphics[width=\linewidth]{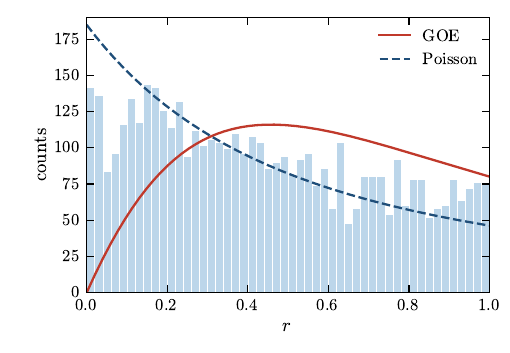}
    \caption{}
    \label{fig:lss_resolved_k0}
  \end{subfigure}

  \caption{Resolving the island index turns Poisson statistics into those of the Gaussian orthogonal ensemble. Level statistics for $\hat H(\lambda)$ at $N=17$, where the island index determines the total quasimomentum.
    (a)~Mean gap ratio $\langle r\rangle$ with and without the index
    resolved. The sector containing $K=0$ is shown separately. Horizontal lines mark the Poisson ($0.386$) and Gaussian orthogonal ensemble (GOE, $0.531$) values.
    (b)~Histogram of the gap ratio $r$ at $\lambda=1$ with the index unresolved, which is Poissonian, as for a superposition of independent sectors.
    (c)~The same with the index resolved, combining the ratios of all nine sectors, $\langle r\rangle=0.522$, close to the GOE value.
    (d)~The same within the exceptional sector containing $K=0$, where reflection
    acts unitarily and splits the sector in two; the distribution is a superposition of two spectra, $\langle r\rangle=0.436$, below the Gaussian orthogonal value. Curves in (b)--(d) are the Poisson and GOE distributions, scaled to the number of ratios.}
  \label{fig:lss}
\end{figure*}

Each translation sector has Gaussian orthogonal statistics, because reflection maps $K\to-K$ and is not a symmetry
within a sector, while its product with $\hat{\mathcal Z}$ and complex conjugation $\mathcal K$, $\hat R\hat{\mathcal Z}\mathcal K$, is an antiunitary symmetry that fixes each sector and squares to one. Complex conjugation alone reverses the sign of $\hat H(\lambda)$, since each term carries one $\hat\sigma^y$. The sector containing $K=0$ is the exception. There reflection acts unitarily within the sector and splits it
into two parity sectors, giving $\langle r\rangle=0.436$. Resolving reflection gives $0.530\pm0.006$ in each parity sector, the Gaussian orthogonal value. The combined value lies about two statistical errors above the value $0.423$ of two superposed independent spectra~\cite{giraud_2022}, which holds also for the unequal dimensions $4112$ and $3600$ of the two parity sectors. At small $\lambda$ the combined value falls far below the Poisson value, to $0.108$ at $\lambda=0.01$, while the two parity sectors give $0.378$ and $0.391$. Levels of opposite parity that are degenerate in the free model stay close and do not repel. These close pairs give the low values of the $K=0$ curve in Fig.~\ref{fig:lss}(a) at small $\lambda$. Combining the ratios of all nine sectors gives $0.522$ [Fig.~\ref{fig:lss}(c)], slightly below the Gaussian orthogonal value, because this sector is included. On a ring whose size is not prime the index is coarser than the quasimomentum, and an island contains several momentum sectors. For example, at $N=15$ the translation sectors of $\hat\jmath_3$ are labeled by $K$ modulo $5$, and each translation sector with $c\neq0$ combines three momentum sectors with distinct spectra. At $\lambda=1$ such a sector gives $\langle r\rangle=0.403$ to $0.407$, the value $0.403$ of three superposed independent spectra~\cite{giraud_2022}, and resolving $K$ within it gives $0.52$ to $0.57$, each value uncertain by about $0.01$. 
\section{\label{sec:conclusion}Discussion and outlook}

We asked three questions: (i) which circuit rules have an integrable continuous-time counterpart; (ii) how the conservation laws of a circuit and its Hamiltonian correspond as the time step varies; and (iii) what mixing in a second rule does to the conserved structure of the Hamiltonian. To answer the first, among rules on three sites a free continuous-time dynamics arises only for the Goldilocks rule and its complement, with a gate that rotates each qubit about an axis perpendicular to the control axis. The resulting Hamiltonian is the cluster model in a transverse field at its critical point. To the second, each local conservation law of this Hamiltonian that is quadratic in the fermions has a partner in the circuit at every Trotter step, unchanged, rotated on one sublattice or sheared by an amount we give in closed form. On the half-turn family the correspondence holds only at the full step. To the third, the islands of a current stay exact whenever the ring length divided by its common divisor with the range of the current is a power of an odd prime, including on rings of odd length. Once the perturbation is about a tenth of the coupling and the remaining symmetries are resolved, the spectrum inside each island is chaotic.

Both families depart from the usual picture of Trotterization, in which a large step degrades the physics. On the rotation family a Trotter step far too large to approximate the evolution keeps every local conservation law of the Hamiltonian, and the order of the two layers changes only the form of each law. On the half-turn family only the full step is integrable. There the circuit is a free Trotter step written in a basis rotated on every other qubit, while at every smaller step the same gates discretize an interacting Hamiltonian, which is chaotic in our numerics.

The islands are sectors of a power of the translation, read through the spectrum of a current, so every evolution with that symmetry has them, Hamiltonian or circuit. The two differ in how the second rule acts at first order. In the circuit its free part rotates the density-like charges among themselves. In the Hamiltonian the same part reaches a degenerate level only through two zero modes, with a weight that falls as the inverse square root of the ring length. In both, only the part that breaks fermion parity changes the currents at first order.

Periodically driven systems host topological phases that no static Hamiltonian has, and integrability may likewise have a form of its own in discrete time. The half-turn circuits are integrable at one step size, while the Hamiltonian they discretize is not. Are there circuits that are integrable while no Hamiltonian they approximate is integrable at any step, and what invariant of a circuit would detect such circuits? For quantum simulation the answer would make the Trotter step a design parameter that protects the conservation laws on which an experiment relies.

Our classification covers rules on three sites. On more sites the control can depend on four or more neighbors, and a half turn of the target qubit becomes a phase on larger groups of qubits. Do these phases still cancel between layers for some rules, so that discretization creates integrability beyond the Goldilocks rule?

The Hamiltonian of the rotation family sits at a quantum critical point that the continuum describes by free Majorana fields, while the islands come from the arithmetic of a finite ring. How do its conservation laws and the islands appear in that field theory, and does any trace of the arithmetic of the ring remain in the continuum?

The Hamiltonian of the rotation family needs a three-body cluster coupling, which an analog simulator would have to engineer, and it would reach rings of odd length that no brickwork circuit realizes. On a digital processor a single gate parameter, the step of the half-turn circuit, switches integrability off. The same device could then compare how an integrable and an interacting circuit lose their conservation laws under the same noise.

\begin{acknowledgments}
We thank Sarang Gopalakrishnan, Eva-Maria Graefe and Nicole Yunger Halpern for discussions. This material is based upon work supported by the U.S. National Science Foundation under Grant No.~PHY-2515059. 
TP is supported by 
the European
Research Council (ERC) through the Advanced Grant
QUEST (Grant Agreement No.~101096208), and the
Slovenian Research and Innovation Agency (ARIS)
through Research Programme P1-0402.
LDC thanks Maksym Serbyn for hosting him during the sabbatical in which this work was developed and completed.
\end{acknowledgments}

\section*{AI-use statement}
Claude (Anthropic) and Gemini (Google) were used as drafting and verification aids under author direction; all numerical and analytical results and text were reviewed and approved by the authors.

\appendix

\section{\label{app:fermionization}Majorana fermionization of the $T_6$ Hamiltonian}

We take the gate of Eq.~\eqref{eq:gateV}, with generator $(\pi/4)\hat\sigma^y$, and the local term $\hat h_j$ of Eq.~\eqref{eq:density}. Both terms of $\hat h_j$ carry an even number of
$\hat\sigma^x,\hat\sigma^z$ factors, so $\hat H_{T_6}=\sum_j\hat h_j$ commutes with the
parity $\hat{\mathcal P}=\prod_j\hat\sigma^y_j$.

The Jordan--Wigner string runs along $\hat\sigma^y$. With Majorana operators
\begin{align}
  \gamma_j=\hat a_j+\hat a_j^\dagger,\qquad
  \eta_j=i\big(\hat a_j^\dagger-\hat a_j\big),
  \label{eq:maj}
\end{align}
obeying $\{\gamma_j,\gamma_{j'}\}=\{\eta_j,\eta_{j'}\}=2\delta_{jj'}$,
$\{\gamma_j,\eta_{j'}\}=0$, the map is
\begin{equation}
  \begin{aligned}
  \hat\sigma^y_j&=-i\gamma_j\eta_j=\hat{\mathbb I}-2\hat n_j,\\
  \hat\sigma^z_j&=\hat\Lambda_j\gamma_j,\qquad
  \hat\sigma^x_j=\hat\Lambda_j\eta_j,\\
  \hat\Lambda_j&=\prod_{j'<j}\hat\sigma^y_{j'} .
  \end{aligned}
  \label{eq:jw}
\end{equation}
The string $\hat\Lambda_j$ acts on sites $j'<j$ only, commutes with every Majorana operator at sites
$\ge j$, and satisfies $\hat\Lambda_j^2=\hat{\mathbb I}$.

Using $\hat\Lambda_{m+1}=\hat\Lambda_m\hat\sigma^y_m$ and $\gamma_m\hat\sigma^y_m=-i\eta_m$,
\begin{align}
  \hat\sigma^z_m\hat\sigma^z_{m+1}
   &=\hat\Lambda_m\gamma_m\,\hat\Lambda_m\hat\sigma^y_m\gamma_{m+1}
  \nonumber\\
   &=\gamma_m\hat\sigma^y_m\gamma_{m+1}=-i\,\eta_m\gamma_{m+1}.
  \label{eq:NN}
\end{align}
The controlled term follows from
$\hat\sigma^z_{j-1}\hat\sigma^z_{j+1}=(\hat\sigma^z_{j-1}\hat\sigma^z_j)(\hat\sigma^z_j\hat\sigma^z_{j+1})$
and $\gamma_j\eta_j=i\hat\sigma^y_j$,
\begin{align}
  \hat\sigma^z_{j-1}\hat\sigma^z_{j+1}
   =(-i\eta_{j-1}\gamma_j)(-i\eta_j\gamma_{j+1})
   =-i\,\hat\sigma^y_j\,\eta_{j-1}\gamma_{j+1},
  \label{eq:NNN}
\end{align}
and then, with $(\hat\sigma^y_j)^2=\hat{\mathbb I}$,
\begin{align}
  \hat\sigma^z_{j-1}\hat\sigma^y_j\hat\sigma^z_{j+1}
   =\hat\sigma^y_j\big(-i\hat\sigma^y_j\eta_{j-1}\gamma_{j+1}\big)
   =-i\,\eta_{j-1}\gamma_{j+1}.
  \label{eq:cancellation}
\end{align}
The central $\hat\sigma^y_j$ cancels the density factor of \eqref{eq:NNN}, and the
controlled term is a product of two Majorana operators on next-nearest neighbors, with no operator on the
controlled site.

Substituting $\hat\sigma^y_j=-i\gamma_j\eta_j$ and \eqref{eq:cancellation} into \eqref{eq:density} gives Eq.~\eqref{eq:Hmaj-main}, an on-site term and a range-two term, each quadratic in the Majorana operators.

In Dirac operators, with
$-i\gamma_j\eta_j=\hat{\mathbb I}-2\hat n_j$ and
$i\eta_m\gamma_n=-(\hat a^\dagger_m\hat a_n+\hat a^\dagger_n\hat a_m)
-(\hat a^\dagger_m\hat a^\dagger_n-\hat a_m\hat a_n)$ for $m\neq n$,
\begin{equation}
  \begin{aligned}
  \hat H_{T_6}={}&gN-2g\sum_j\hat n_j
   -g\sum_j\big(\hat a^\dagger_{j-1}\hat a_{j+1}+\mathrm{h.c.}\big)\\
   &-g\sum_j\big(\hat a^\dagger_{j-1}\hat a^\dagger_{j+1}-\hat a_{j-1}\hat a_{j+1}\big).
  \end{aligned}
  \label{eq:Hdirac}
\end{equation}
With open boundaries, Eqs.~\eqref{eq:Hmaj-main} and~\eqref{eq:Hdirac} equal the sum of Eq.~\eqref{eq:density} over sites, and on a ring the map holds separately in the two fermion-parity sectors. The spin Hamiltonian commutes with
$\hat{\mathcal P}=(-1)^{\hat N_f}$, with $\hat N_f=\sum_j\hat n_j$ the fermion number. In the sector $\hat{\mathcal P}=+1$ ($-1$) it equals Eq.~\eqref{eq:Hdirac} with antiperiodic (periodic)
boundary conditions, momenta $k=2\pi(\nu+\tfrac12)/N$ ($k=2\pi\nu/N$) with integer $\nu$.

With $\hat a_j=N^{-1/2}\sum_k e^{ikj}\hat a_k$, the pair sums keep only the odd
part of $e^{\pm ikd}$,
\begin{align}
  \sum_j\hat a^\dagger_j\hat a^\dagger_{j+d}=i\sum_k\sin(kd)\,\hat a^\dagger_k\hat a^\dagger_{-k},
\end{align}
and \eqref{eq:Hdirac} at $d=2$ becomes
\begin{equation}
  \begin{gathered}
  \hat H_{T_6}=gN+\sum_k\xi_k\,\hat n_k
   +\frac12\sum_k\big(\Delta_k\,\hat a^\dagger_k\hat a^\dagger_{-k}+\mathrm{h.c.}\big),
  \\
  \xi_k=-4g\cos^2 k,\qquad \Delta_k=-2ig\sin2k .
  \end{gathered}
  \label{eq:HBdG}
\end{equation}
With the Nambu spinor $\Psi_k=(\hat a_k,\hat a^\dagger_{-k})^{\rm T}$, Eq.~\eqref{eq:HBdG} equals $\tfrac12\sum_k\Psi_k^\dagger M_H(k)\Psi_k$ up to a constant, with Pauli matrices $\tilde{\boldsymbol\sigma}$ acting on the two components and the Bloch matrix $M_H(k)=\xi_k\tilde\sigma^z-\mathrm{Im}\,\Delta_k\,\tilde\sigma^y=-4g\cos k\,(\cos k\,\tilde\sigma^z-\sin k\,\tilde\sigma^y)$. Its eigenvalues $\pm E_k$, with $E_k=\sqrt{\xi_k^2+|\Delta_k|^2}=4g\,\lvert\cos k\rvert$, give the single band of Eq.~\eqref{eq:Ek}, with exact zero modes at $k=\pm\pi/2$.
\section{\label{app:currents}Currents in the Majorana representation}

Inverting \eqref{eq:maj},
\begin{align}
  \hat a_j=\tfrac12(\gamma_j+i\eta_j),\qquad
  \hat a_j^\dagger=\tfrac12(\gamma_j-i\eta_j).
  \label{eq:inverse}
\end{align}
For $m\neq n$ the cross terms cancel by anticommutation, leaving a hopping term quadratic in the Majorana operators,
\begin{align}
  \hat a_m^\dagger\hat a_n-\hat a_n^\dagger\hat a_m=\tfrac12(\gamma_m\gamma_n+\eta_m\eta_n).
  \label{eq:bond}
\end{align}
The fermion current \eqref{eq:current} does not contain any pairing terms,
\begin{align}
  \hat\jmath_d=-i\sum_j\big(\gamma_{j+d}\gamma_j+\eta_{j+d}\eta_j\big)
   =-4\sum_k\sin(kd)\,\hat n_k .
  \label{eq:jd-majorana}
\end{align}

For the currents written as Pauli strings, Eq.~\eqref{eq:jspin}, the $\hat\sigma^y$ string between the
endpoints telescopes against the Jordan--Wigner strings of the endpoint operators. With $\hat\Lambda_{j+1}=\hat\Lambda_j\hat\sigma^y_j$, $[\hat\Lambda_j,\gamma_j]=[\hat\Lambda_j,\eta_j]=0$, and $\hat\Lambda_j^2=\hat{\mathbb I}$,
\begin{align}
  \hat\sigma^x_j\Big(\prod_{j'=j+1}^{j+d-1}\hat\sigma^y_{j'}\Big)\hat\sigma^z_{j+d}
   &=i\,\gamma_j\gamma_{j+d},\nonumber\\[2pt]
  \hat\sigma^z_j\Big(\prod_{j'=j+1}^{j+d-1}\hat\sigma^y_{j'}\Big)\hat\sigma^x_{j+d}
   &=-i\,\eta_j\eta_{j+d}.
  \label{eq:tel-b}
\end{align}
Subtracting and summing over $j$, the Pauli strings of Eq.~\eqref{eq:jspin} give
\begin{align}
  i\sum_j\big(\gamma_j\gamma_{j+d}+\eta_j\eta_{j+d}\big)
   =\hat\jmath_d,
  \label{eq:jspin-maj}
\end{align}
the fermion current of range $d$ of \eqref{eq:jd-majorana}. 
\section{\label{app:islands}Islands}

The island rule of Sec.~\ref{sec:island-theorem} is proved in Ref.~\cite{patnaik_paper1_2026}, whose appendix constructs the island index $\Phi_d$ from the momentum occupations and shows that the eigenvalue of $\hat\jmath_d$ fixes it through the quasimomentum, that no finer index exists and that the two parity sectors give the same index. The identity between $\hat\jmath_d$ and $\hat\tau^{\,h}$ relates operators and does not involve the Hamiltonian. Its proof in Ref.~\cite{patnaik_paper1_2026} uses an even ring only to make $h$ even, so that $\hat\tau^{\,h}$ is a symmetry of the circuit. Every power of $\hat\tau$ is a symmetry of the Hamiltonian, so the rule holds on odd rings and for currents of odd range. Table~\ref{tab:islands} includes examples at $N=9$ and $15$.

\subsection{\label{app:isl-notation}Factors of two and odd divisors}

Condition~\eqref{eq:rule} separates into a condition on the factors of $2$ in $d$ and $N$ and one on their largest odd divisors. If $N$ contains more factors of $2$ than $d$, $N'$ is even and $\hat\jmath_d$ does not form islands. If both contain the same number, $N'$ and $d'$ are odd and the translation sectors fold in pairs, so there are at least $\tfrac12(p+1)$ islands. If $d$ contains more, $N'$ is odd and $d'$ even, and there are at least $p$ islands. In the last two cases $p^{\,b}$ is the largest odd divisor of $N$ divided by the greatest common divisor of the largest odd divisors of $d$ and $N$, and it must be a prime power. The factors of $2$ therefore determine whether islands exist and whether they fold, and the odd divisors determine how many there are.
\begin{enumerate}
\item[(i)] If $N$ is a power of two, no current forms islands, since every $N'$ is a power of two.
\item[(ii)] If $N$ is even and $d$ is odd, $\gcd(d,N)$ is odd and $N'$ is even, so $\hat\jmath_d$ does not form islands. On even rings only even-range currents form islands, although $\hat H_{T_6}$ conserves the currents of every range (Appendix~\ref{app:conservation}).
\item[(iii)] If $N=p^{\,b}$ is an odd prime power, $N'$ is an odd prime power for every $d$ that is not a multiple of $N$, and every current forms islands.
\item[(iv)] If $N$ is odd with two distinct prime factors, only the currents whose $N'$ is a single prime power form islands. At $N=15$, $\hat\jmath_3$ ($N'=5$) and $\hat\jmath_5$ ($N'=3$) form islands and $\hat\jmath_1$ ($N'=15$) does not.
\end{enumerate}

\subsection{\label{app:isl-index}Index from the momentum occupations}

 The fermion parity $\hat{\mathcal P}=\prod_j\hat\sigma^y_j=(-1)^{\hat N_f}$ commutes with $\hat H_{T_6}$ and with the even part $\hat H^{+}_{T_1}$ of the perturbation, and it anticommutes with the odd part $\hat H^{-}_{T_1}$ (Appendix~\ref{app:T1}). Quasimomentum is an exact quantum number of the perturbed dynamics at every $\lambda$, while the three-Majorana string terms \eqref{eq:T1-odd-a}--\eqref{eq:T1-odd-b} change the fermion parity at first order. The perturbation can therefore connect any two eigenvalues of $\hat\jmath_d$ whose states share a quasimomentum.

On the integer momentum grid, $k=2\pi\nu/N$ with integer $\nu$, the modes fall into $N'$ classes $\rho\equiv\nu d'$ modulo $N'$, and a mode of class $\rho$ contributes $-4\sin(2\pi\rho/N')$ to the eigenvalue of $\hat\jmath_d$. For $N'=p^{\,b}$ the island index of an eigenvalue is the sum of the class numbers of the occupied modes, modulo $p$; it does not depend on which occupations produce the eigenvalue~\cite{patnaik_paper1_2026}, and the same reference treats the half-integer grid. On a Fock state with occupied modes $\nu$, $\hat\tau^{\,h}$ has eigenvalue $\exp(-2\pi ih\sum\nu/N)=\exp(-2\pi i d'\sum\nu/p)$, and since $\rho\equiv\nu d'$ modulo $N'$ and $p$ divides $N'$, $d'\sum\nu\equiv\sum\rho$ modulo $p$. The eigenvalue of $\hat\tau^{\,h}$ is therefore $\omega^{-\sum\rho}$, which is Eq.~\eqref{eq:id-evendp} on the integer grid. Reference~\cite{patnaik_paper1_2026} shows in addition that the eigenvalue $q$ of $\hat\jmath_d$ fixes $\sum\rho$ modulo $p$ when $N'=p^{\,b}$, which rests on the integer relations among the values $\sin(2\pi\rho/N')$, and that the half-integer grid gives the same index. For small $N'$ the index has a closed form. At $N'=3$ the single-mode values are $0$ and $\pm2\sqrt3$, the eigenvalues are integer multiples of $2\sqrt3$, and $\Phi_d(q)=-q/2\sqrt3$ modulo $3$. At $N'=5$ the values $\sin(2\pi/5)$ and $\sin(4\pi/5)$ have an irrational ratio, so $q=-4[n_1\sin(2\pi/5)+n_2\sin(4\pi/5)]$ fixes the integers $n_1$ and $n_2$, with $n_1$ ($n_2$) the number of occupied modes of class $1$ ($2$) minus that of class $4$ ($3$), and $\Phi_d(q)=n_1+2n_2$ modulo $5$. The parity-odd terms of Appendix~\ref{app:T1} move a state between the two momentum grids at fixed quasimomentum, so an index defined on one grid alone is not conserved. At $(N,d)=(12,3)$, with $N'=4$, an index modulo $2$ can be defined on the integer grid alone, and these terms connect its values, so the transition matrix is a single component~\cite{patnaik_paper1_2026}.

\subsection{\label{app:isl-pair}Currents of range \texorpdfstring{$d$}{d} and \texorpdfstring{$N-d$}{N-d}}

For $1\le d<N/2$ the currents $\hat\jmath_d$ and $\hat\jmath_{N-d}$ have the same $N'$, since $\gcd(N-d,N)=\gcd(d,N)$, so either both form islands or neither does. When they do, $N'$ is odd and $d'$ and $N'-d'$ have opposite parity, so exactly one of the two folds, and their island counts are $p$ and $\tfrac12(p+1)$. The two currents are related by $\hat\jmath_{N-d}=\hat{\mathcal P}\hat\jmath_d$, so they agree in one parity sector and differ in sign in the other. For odd $N$ every row of Table~\ref{tab:islands} therefore also describes $\hat\jmath_{N-d}$, with the fold exchanged.

\subsection{\label{app:isl-num}Worked cases}

At $N=12$ the two currents that form islands are $\hat\jmath_4$ and $\hat\jmath_8$,
both with $N'=3$ and $p=3$, and they differ only in $d'$. The
identities \eqref{eq:id-evendp}--\eqref{eq:id-odddp} read
\begin{align}
  \cos\!\Big(\frac{\pi\,\hat\jmath_4}{3\sqrt3}\Big)
   =\tfrac12\big(\hat\tau^{4}+\hat\tau^{-4}\big),
  \qquad
  \exp\!\Big(\frac{i\pi\,\hat\jmath_8}{3\sqrt3}\Big)=\hat\tau^{8},
  \label{eq:id12}
\end{align}
with $h=4$ and $8$. For $\hat\jmath_4$ no power of $\hat\tau$ satisfies the unfolded identity, so the fold of Sec.~\ref{sec:island-theorem} already appears at the operator level. The spectrum of $\hat\jmath_4$ is
$2\sqrt3\,\{-4,\dots,4\}$, and \eqref{eq:id12} partitions it into
$\mathcal I_0=2\sqrt3\{0,\pm3\}$ of dimension $1376$ and
$\mathcal I_{\pm1}=2\sqrt3\{\pm1,\pm2,\pm4\}$ of dimension $2720$, the islands of Fig.~\ref{fig:islands}(a).

The density-like charges do not show any island structure. Under the perturbation at $N=8$, $10$ and $12$, the charge transition matrices of $\hat Q_1$ and $\hat Q_5$ each form a single connected component. For comparison, the same calculation gives one component for $\hat\jmath_4$ at $N=8$, where $N'=2$, and five at $N=10$, where $N'=5$ and $d'$ is even.

\section{\label{app:conservation}Bloch matrices of the conserved operators}

Each conservation law of Sec.~\ref{sec:free-ham} reduces to a cancellation between neighboring Majorana pairs. For Majorana operators with $\{w_a,w_b\}=2\delta_{ab}$, the anticommutation relations give
\begin{align}
  [w_aw_b,\,w_{a'}w_{b'}]
   &=2\big(\delta_{ba'}\,w_aw_{b'}-\delta_{aa'}\,w_bw_{b'}
  \nonumber\\
   &\qquad +\delta_{bb'}\,w_{a'}w_a-\delta_{ab'}\,w_{a'}w_b\big).
  \label{eq:comm2}
\end{align}
A cross term between a $\gamma$ and an $\eta$ vanishes, since the two species never
share an index. Every commutator below reduces to \eqref{eq:comm2} summed over the
lattice.

\subsection{Currents of every range}

Write the current \eqref{eq:jd-majorana} as $\hat\jmath_d=-2i(\hat\jmath^{\,\gamma}_d+\hat\jmath^{\,\eta}_d)$ with
$\hat\jmath^{\,\gamma}_d=\tfrac12\sum_j\gamma_{j+d}\gamma_j$ and
$\hat\jmath^{\,\eta}_d=\tfrac12\sum_j\eta_{j+d}\eta_j$, and split $\hat H_{T_6}$ of
\eqref{eq:Hmaj-main} into the on-site term $\hat H_{\rm on}=-ig\sum_j\gamma_j\eta_j$ and the
range-two hop $\hat H_{\rm hop}=ig\sum_j\eta_{j-1}\gamma_{j+1}$. The on-site term contributes
\begin{align}
  [\hat\jmath^{\,\gamma}_d,\hat H_{\rm on}]=-ig\sum_j\big(\gamma_{j+d}\eta_j-\gamma_j\eta_{j+d}\big),\\
  [\hat\jmath^{\,\eta}_d,\hat H_{\rm on}]=-ig\sum_j\big(\gamma_j\eta_{j+d}-\gamma_{j+d}\eta_j\big),
\end{align}
and the two channels cancel. The hop gives
$[\hat\jmath^{\,\gamma}_d,\hat H_{\rm hop}]=-[\hat\jmath^{\,\eta}_d,\hat H_{\rm hop}]
=ig\sum_j\big(\eta_j\gamma_{j+d+2}-\eta_j\gamma_{j+2-d}\big)$,
so the two channels cancel again. Therefore
\begin{align}
  [\hat\jmath_d,\hat H_{T_6}]=0\quad\text{for every }d .
\end{align}
The cancellation uses only translation invariance and the quadratic form, so every
translation-invariant quadratic Hamiltonian conserves the currents of every range.

The two shortest currents are the total currents of the two simplest charges. For a charge $\hat Q=\sum_j\hat q_j$ on an open chain, the continuity equation makes $i[\hat H_{T_6},\hat B[\hat Q]]$, with $\hat B[\hat Q]=\sum_j j\,\hat q_j$, the total current of $\hat Q$~\cite{surace_weak_2023}. With the local term $\hat h_j$ of Eq.~\eqref{eq:density} and the density $\hat\sigma^z_j\hat\sigma^z_{j+1}$ of $\hat Q_1$, away from the ends of the chain,
\begin{align}
  i\big[\hat H_{T_6},\hat B[\hat H_{T_6}]\big]=2g^2\,\hat\jmath_2,\qquad
  i\big[\hat H_{T_6},\hat B[\hat Q_1]\big]=-2g\,\hat\jmath_1 .
  \label{eq:totcur}
\end{align}
Repeated commutators with $\hat B[\hat H_{T_6}]$, the boost of integrable spin chains~\cite{vanicat_integrable_2018}, starting from $\hat H_{T_6}$, $\hat Q_1$ and $\hat\jmath_1$, generate every conserved operator that is quadratic in the Majorana operators and unchanged by the one-site translation $\hat\tau$, for pairs of Majorana operators up to eight sites apart on a ring of $48$ sites. The boost cannot produce the sublattice halves treated below, which are unchanged only by $\hat\tau^2$, so the count $4r-5$ of Sec.~\ref{sec:charges} rests on the Bloch matrices.

\subsection{Density-like charges}

By \eqref{eq:NN}, $\hat Q_1=\sum_m\hat\sigma^z_m\hat\sigma^z_{m+1}=-i\sum_m\eta_m\gamma_{m+1}$.
Each term gives, through \eqref{eq:comm2},
\begin{align}
  \big[\eta_m\gamma_{m+1},\hat H_{\rm on}\big]
   &=-2ig\big(\eta_m\eta_{m+1}-\gamma_m\gamma_{m+1}\big),\\
  \big[\eta_m\gamma_{m+1},\hat H_{\rm hop}\big]
   &=\phantom{-}2ig\big(\eta_{m-1}\eta_m-\gamma_{m+1}\gamma_{m+2}\big).
\end{align}
Summed over $m$, the $\eta\eta$ and the $\gamma\gamma$ pieces each telescope, and
\begin{align}
  [\hat Q_1,\hat H_{T_6}]=0 .
\end{align}
The charge $\hat Q_5$ of \eqref{eq:Q5} is the sum of terms on two and on four neighboring sites,
$i\sum_j\gamma_j\eta_{j+1}-i\sum_j\eta_j\gamma_{j+3}$, and the same telescoping gives
$[\hat Q_5,\hat H_{T_6}]=0$.

\subsection{Single-chain charges and sublattice halves}

For $N$ even, group the Majorana operators by sublattice. Equation~\eqref{eq:Hmaj-main} gives $\hat H_{T_6}=g(\hat E_{\rm e}+\hat E_{\rm o})$ with
\begin{align}
  \hat E_s=\sum_{j\in s}\big(-i\gamma_j\eta_j+i\eta_j\gamma_{j+2}\big),
  \label{eq:Es-maj}
\end{align}
a Majorana chain on the sites of $s$, and the Jordan--Wigner map of Appendix~\ref{app:fermionization} gives
\begin{align}
  \hat F_s=i\sum_{j\in s}\big(\gamma_j\eta_{j+2}-\eta_j\gamma_{j+4}\big).
  \label{eq:Fs-maj}
\end{align}
The two chains do not share any Majorana operator, so an operator on one chain commutes with every operator on the other. Within a chain every term of $\hat E_s$ and $\hat F_s$ couples an $\eta$ on one site to a $\gamma$ on another. Writing $\hat O=i\sum_{m,r}a(r)\,\eta_m\gamma_{m+r}$, with $m$ and $r$ counted in chain sites, and $c(k)=\sum_r a(r)e^{-2ikr}$, since one chain site spans two sites of the ring, one has $c_E(k)=1+e^{-2ik}$ and $c_F(k)=-(e^{2ik}+e^{-4ik})$, so $c_F/c_E=1-2\cos2k$. The Bloch matrix of $\hat F_s$ is therefore $1-2\cos 2k$ times that of $\hat E_s$, the two commute, and $\hat F_s$ is conserved. The sublattice half of an even-range current is a hopping term $\gamma\gamma+\eta\eta$ within one chain, with a Bloch matrix proportional to the identity, and commutes with $\hat E_s$ by the argument for the currents applied to one chain. The odd-range currents, $\hat Q_1$, $\hat Q_5$ and their halves join a Majorana operator on one chain to one on the other. Their Bloch matrices between the chains are proportional to the identity for the currents and to the chain's Bloch matrix for $\hat Q_1$ and $\hat Q_5$, and because the two chains have the same Bloch matrix, each commutes with $\hat E_{\rm e}+\hat E_{\rm o}$.

\section{\label{app:T1}Parity decomposition of the \texorpdfstring{$T_1$}{T1} perturbation}

The $T_1$ density, $\hat h^{T_1}_j=J\,\hat P^{00}_j(i\log \hat V)_j$ with
$\hat P^{00}_j=\tfrac14(\hat{\mathbb I}+\hat\sigma^z_{j-1})(\hat{\mathbb I}+\hat\sigma^z_{j+1})$,
so that $\hat H_{T_1}=\sum_j\hat h^{T_1}_j$ in $\hat H(\lambda)=\hat H_{T_6}+\lambda\hat H_{T_1}$, splits under the parity
$\hat{\mathcal P}=\prod_j\hat\sigma^y_j$ into an even and an odd part, $\hat H_{T_1}=\hat H^{+}_{T_1}+\hat H^{-}_{T_1}$, and the two
parts act on the fermions in different ways.

\subsection{Even part}

By \eqref{eq:cancellation} and $\hat\sigma^y_j=-i\gamma_j\eta_j$, the even-parity part
is quadratic; with $g_1\equiv g/2$,
\begin{align}
  \hat h^{T_1,+}_j&=g_1\big(\hat\sigma^y_j+\hat\sigma^z_{j-1}\hat\sigma^y_j\hat\sigma^z_{j+1}\big)
  \nonumber\\
   &=g_1\big(-i\gamma_j\eta_j-i\eta_{j-1}\gamma_{j+1}\big).
  \label{eq:T1-even}
\end{align}
The on-site term matches $\hat H_{T_6}$ of \eqref{eq:Hmaj-main}; the range-two hop
carries the opposite sign. In the Nambu basis its Bloch matrix is
\begin{align}
  v_k=-4g_1\sin k\,\big(\sin k\,\tilde\sigma^z+\cos k\,\tilde\sigma^y\big),
  \label{eq:tkernel}
\end{align}
orthogonal to $\mathbf e_k\cdot\tilde{\boldsymbol\sigma}$, the direction that the Bloch matrices of $\hat
H_{T_6}$, $\hat Q_1$ and $\hat Q_5$ share [Eq.~\eqref{eq:kernels}]. The even part is a
translationally invariant quadratic form, so it conserves every current
(Appendix~\ref{app:conservation}). It does not commute with $\hat H_{T_6}$. The
Bloch matrices $M_H(k)$ and $v_k$ are orthogonal, so the perturbed Bloch matrix $M_H(k)+\lambda v_k$
has magnitude
\begin{align}
  E_k(\lambda)=\sqrt{16g^2\cos^2 k+16g_1^2\lambda^2\sin^2 k},
  \label{eq:Ek-lam}
\end{align}
so the zero modes at $k=\pm\pi/2$ move to $E_{\pm\pi/2}(\lambda)=2g\lambda$. The
rotation of the Bloch direction carries $\hat Q_1$ and $\hat Q_5$ off the shared
axis, so both change at first order in $\lambda$.

\subsection{Odd part}

The odd-parity part carries the Jordan--Wigner string. With
$\hat\Lambda_{j-1}=\prod_{j'<j-1}\hat\sigma^y_{j'}$,
\begin{align}
  \hat\sigma^z_{j-1}\hat\sigma^y_j&=-i\,\hat\Lambda_{j-1}\,\gamma_{j-1}\gamma_j\eta_j,
  \label{eq:T1-odd-a}\\
  \hat\sigma^y_j\hat\sigma^z_{j+1}&=-i\,\hat\Lambda_{j-1}\,\gamma_{j-1}\eta_{j-1}\gamma_{j+1}.
  \label{eq:T1-odd-b}
\end{align}
Both are three-Majorana operators dressed by the string, and both change the
fermion parity. The odd part does not commute with the currents, $[\hat\jmath_d,\hat H^{-}_{T_1}]\neq0$. Because the even part conserves every current, only the odd part can change a current at first order, and its restriction to the degenerate levels of $\hat H_{T_6}$ determines which currents it changes. Table~\ref{tab:plateaus} gives the first-order ratios of the two parts at $N=12$, and Ref.~\cite{patnaik_paper1_2026} carries out the same
analysis for the circuit.

\section{\label{app:circuit-ham}Floquet Hamiltonian of the circuit}

The Floquet operator and the Hamiltonian built from the same local
rule are distinct dynamical systems. The Floquet Hamiltonian $\hat H_{\rm F}=i\log\hat U_F$, with $\hat U_F=\hat U(1)$ the Floquet operator, differs from the Hamiltonian $\hat H_{T_6}$ of Sec.~\ref{sec:model}.

\subsection{Baker--Campbell--Hausdorff correction}

One Floquet step is a product of two layers,
\begin{align}
  \hat U_F=e^{-i\hat H^{(\mathrm o)}}\,e^{-i\hat H^{(\mathrm e)}},
  \label{eq:UF-split}
\end{align}
where $\hat H^{(\mathrm e)}$ and $\hat H^{(\mathrm o)}$ collect the local terms $\hat h_j$ on the even and odd sublattices (Sec.~\ref{sec:trotter}), the even layer acting first as in Eq.~\eqref{eq:trotter}, and the step is set to $\Delta t=1$. The two layers do not commute. Baker--Campbell--Hausdorff gives
\begin{align}
  \hat H_{\rm F} =\hat H^{(\mathrm o)}+\hat H^{(\mathrm e)} -\tfrac{i}{2}\big[\hat H^{(\mathrm o)},\hat H^{(\mathrm e)}\big]+\cdots
  \label{eq:bch}
\end{align}
The Hamiltonian is the zeroth-order term,
$\hat H_{T_6}=\hat H^{(\mathrm o)}+\hat H^{(\mathrm e)}$, so the two descriptions
differ by
\begin{align}
  \hat\Delta\equiv\hat H_{\rm F}-\hat H_{T_6}
   &=-\tfrac{i}{2}\big[\hat H^{(\mathrm o)},\hat H^{(\mathrm e)}\big]+\cdots
   \nonumber\\
   &=g^2\big(\hat S_{\rm e}-\hat S_{\rm o}\big)+\cdots .
  \label{eq:Delta}
\end{align}
The second equality uses Eq.~\eqref{eq:layercomm}. To this order $\hat H_{\rm F}=g\big[(\hat E_{\rm e}+g\hat S_{\rm e})+(\hat E_{\rm o}-g\hat S_{\rm o})\big]$, and the weight $g=\pi/8$ is the first term $\upsilon/4$ of the shear $\tfrac12\tan(\upsilon/2)$ of Eq.~\eqref{eq:tandress} at $\upsilon=\pi/2$, with the same signs on the two chains.

The correction $\hat\Delta$ does not contain a small parameter, since $\hat V_j$ rotates by the fixed angle $\pi/2$, and its leading commutator is $\mathcal O(1)$ in operator norm relative to $\hat H_{T_6}$. Its series does not terminate, since no finite number of nested commutators with $\hat H^{(\mathrm o)}$ annihilates $\hat H^{(\mathrm e)}$.

\subsection{Quasienergy folding}

Equation~\eqref{eq:bch} presumes a branch of the logarithm, and the principal branch places the quasienergies in $(-\pi,\pi]$. Along the circuits of Eq.~\eqref{eq:trotter}, the quasienergies of $\hat U(\Delta t)$ divided
by $\Delta t$ reproduce the spectrum of $\hat H_{T_6}$ to within $2.5\%$ of its largest eigenvalue, $4.105$ at $N=8$, up to the folding threshold $\Delta t=\pi/4.105=0.77$, and at the full step the spectrum has folded, so the principal logarithm of $\hat U_F$ does not continue $\Delta t\,\hat H_{T_6}$. The bare commutator $\lVert[\hat H_{T_6},\hat U(\Delta t)]\rVert_F$ falls as $\Delta t^2$ and at the full step is $0.71\lVert\hat H_{T_6}\rVert_F$.

The charges do not depend on the folding. The operators of Eq.~\eqref{eq:tandress} commute with $\hat U(\Delta t)$ exactly at every $\Delta t$, whether or not the quasienergies have folded (Sec.~\ref{sec:clocks}).

\section{\label{app:methods}Numerical methods}

The Hamiltonian $\hat H(\lambda)=\hat H_{T_6}+\lambda\hat H_{T_1}$ is assembled from Pauli strings and diagonalized densely within sectors of the one-site translation $\hat\tau$, built from orbit representatives with momentum phases. The off-diagonal entries of the charge transition matrix of Eq.~\eqref{eq:ctm} are proportional to $\lambda^2$, and the diagonal ones are quadratic in $\lambda$ with three $\lambda$-independent coefficients, so a single pass gives the matrix at every $\lambda$. For the currents the eigenspaces are sets of momentum Fock states in the two parity sectors and do not need numerical diagonalization. For the figures, each charge is diagonalized once, separately on each set of computational basis states that it does not mix, and the submatrices $\hat\Pi_{q'}\hat H\hat\Pi_q$ are formed with sparse matrix products (Intel MKL) and reduced to squared Frobenius norms in double precision. Level statistics at $N=17$ use dense diagonalization in each momentum sector, which on a prime ring resolves the island index. Eigenvalues closer than $10^{-10}$ are collapsed before ratios are formed, and the ratios are taken over the middle $60\%$ of each spectrum. The same window is used at $N=15$.  For the half-turn Hamiltonians of Table~\ref{tab:rstat} the statistical error is the standard deviation of $\langle r\rangle$ between sectors divided by the square root of their number, and the ratios are taken over the middle half of each spectrum, in sectors of fixed quasimomentum $K\neq0,N/2$ and domain-wall number with dimension at least $300$ at $N=14$ and $1000$ at $N=16$. At $N=18$ we use $K=1,2,5,7$ and the two largest domain-wall sectors, of dimension about $4850$. Autocorrelators and out-of-time-ordered correlators are evaluated from the eigendecomposition of $\hat H(\lambda)$ within each sector, which gives any time without numerical integration. For Fig.~\ref{fig:autocorr} level differences below $10^{-12}$ are set to zero, so that splittings down to $\lambda^3=10^{-12}$ are kept. The plateaus of Table~\ref{tab:plateaus} use $10^{-10}$ at $\lambda=10^{-3}$. At $N=12$ no level splitting lies between $10^{-12}$ and $10^{-10}$, and the only smaller differences are the exact degeneracies of the chiral zero modes, so these plateaus are the long-time limits. Table~\ref{tab:plateausN} compares the full-space plateaus at $N=8$, $10$ and $12$.

\begin{table}[t]
\caption{\label{tab:plateausN}Full-space plateaus of the charges of $\hat H_{T_6}$ under the perturbation at three ring sizes.}
\begin{ruledtabular}
\begin{tabular}{ccccccccc}
$N$ & $\hat\jmath_1$ & $\hat\jmath_2$ & $\hat\jmath_3$ & $\hat\jmath_4$ & $\hat\jmath_5$ & $\hat\jmath_6$ & $\hat Q_1$ & $\hat Q_5$\\
\hline
8 & 0.73 & 0.69 & 0.69 & 0.94 & 0.68 & 0.69 & 0.51 & 0.55\\
10 & 0.68 & 0.76 & 0.58 & 0.77 & 0.51 & 0.75 & 0.58 & 0.53\\
12 & 0.58 & 0.65 & 0.45 & 0.77 & 0.39 & 0.80 & 0.48 & 0.45\\
\end{tabular}
\end{ruledtabular}
\end{table}

 Searches over Pauli strings use $N=10$ and $12$, on which no commutator of a string on five sites with a term of the Hamiltonian or a gate wraps around the ring.

The search for conserved Pauli-string sums takes every Pauli string other than the identity on up to five neighboring sites, sums it over the even or the odd sublattice, and finds the null space of the commutator with the Hamiltonian by singular-value decomposition. The count $4r-5$ solves the same condition for operators quadratic in the Majorana operators. A two-site-periodic quadratic operator on at most $r$ sites combines products of two Majorana operators at most $r-1$ sites apart, and we count the independent combinations whose coefficient matrix commutes with that of $\hat H_{T_6}$, on a ring of $48$ sites, for $r\le12$.

At angle $\pi$ the half-turn Hamiltonian is $\sum_j\hat C^{(6)}_j(\pi/2)(\hat\sigma^x_j-\hat{\mathbb I})$. At $N=8$ and $10$ its spectrum equals that of the Heisenberg antiferromagnet $\pi\sum_m\hat{\mathbf S}_m\cdot\hat{\mathbf S}_{m+1}-\pi N/4$ on the $N$ bonds, restricted to an even number of up spins and taken with periodic and with antiperiodic boundary conditions.

First-order ratios use the degenerate levels of $\hat H_{T_6}$, with energies closer than $10^{-10}$ treated as one level, within each momentum sector and sum the squared Frobenius norms over sectors. Level statistics of the half-turn circuit use the eigenphases of the half-step operator $\hat U_{1/2}$ in sectors of two-site momentum, excluding $0$ and $\pi$, and of domain-wall number, with dimension at least $100$ at $N=12$, $300$ at $N=14$ and $3000$ at $N=16$. One of each pair of momenta related by reflection is kept. The ratios are taken over the whole circle of eigenphases, and the statistical error is the standard deviation of $\langle r\rangle$ between sectors divided by the square root of their number, $0.001$ to $0.009$.

\bibliography{refs}

\end{document}